\documentclass[letterpaper,twocolumn,10pt]{article}
\usepackage[hang,flushmargin]{footmisc}  %
\usepackage{usenix}
\usepackage{inconsolata}  %

\usepackage{tikz,ifthen,xspace}
\usetikzlibrary{arrows.meta,decorations.pathreplacing,patterns,backgrounds}
\usepackage{amsmath,amssymb,booktabs,graphicx,url, xcolor}
\usepackage{amsthm}  %
\usepackage{array,paralist,tabularx}
\usepackage{multirow}
\usepackage{colortbl}  %
\usepackage[compact]{titlesec}
\usepackage{titling}
\usepackage[capitalise,nameinlink]{cleveref}  %
\hypersetup{linkcolor={blue!55!black}}  %

\usepackage{aliascnt}
\theoremstyle{plain}
\newtheorem{theorem}{Theorem}[section]
\newaliascnt{lemma}{theorem}
\newtheorem{lemma}[lemma]{Lemma}
\aliascntresetthe{lemma}
\theoremstyle{definition}
\newaliascnt{definition}{theorem}
\newtheorem{definition}[definition]{Definition}
\aliascntresetthe{definition}
\newaliascnt{remark}{theorem}

\aliascntresetthe{remark}
\crefname{lemma}{Lemma}{Lemmas}
\crefname{definition}{Definition}{Definitions}
\crefname{remark}{Remark}{Remarks}

\newif\ifcomments

\newcommand{\sys}{\textsc{BevoDB}\xspace}  %
\newcommand{\protocol}{\textsc{BevoPIR}\xspace}  %

\newboolean{publicversion}
\setboolean{publicversion}{true}

\ifthenelse{\boolean{publicversion}}{
  \newcommand{\grumbler}[3]{}
  \commentsfalse
  \newcommand{\change}[1]{}
}{
  \newcommand{\grumbler}[3]{\textcolor{#3}{[#1: #2]}}
  \commentstrue
  \newcommand{\change}[1]{\textcolor{blue}{#1}}
}

\pretitle{\begin{center}\LARGE}
\posttitle{\par\end{center}\vskip 0.5em}
\preauthor{\begin{center}\large\setlength{\tabcolsep}{1pt}\lineskip .5em\begin{tabular}[t]{c}}  %
\postauthor{\end{tabular}\par\end{center}}
\predate{\begin{center}}
\postdate{\par\end{center}\vskip -1em} %

\newcommand{\vheading}[1]{\vspace{5pt}\noindent\textbf{#1}}
\newcommand{\myx}{$\times$\xspace}

\newcommand{\vcheck}{\textcolor{green!50!black}{$\checkmark$}}
\newcommand{\vcross}{\textcolor{red!50!black}{$\times$}}
\newcommand{\sref}[1]{\S\ref{#1}}
\newcommand{\hybdiff}[1]{\colorbox{gray!25}{#1}}  %
\newcommand{\ord}[1]{\ensuremath{{#1}^{\mathrm{th}}}}  %

\newcommand{\Z}{\mathbb{Z}}
\newcommand{\Zp}{\Z_p}
\newcommand{\Zq}{\Z_q}
\newcommand{\round}[1]{\left\lfloor #1 \right\rceil}
\newcommand{\qscan}{q_{\mathsf{scan}}}
\newcommand{\qqry}{q_{\mathsf{qry}}}
\newcommand{\qgsw}{q_{\mathsf{gsw}}}
\newcommand{\qpack}{q_{\mathsf{pack}}}
\newcommand{\qfold}{q_{\mathsf{fold}}}
\newcommand{\qresp}{q_{\mathsf{resp},1}}  %
\newcommand{\qrespb}{q_{\mathsf{resp},2}}  %

\newcommand{\gsw}{\mathsf{gsw}}
\newcommand{\pk}{\mathsf{pk}}

\newcommand{\Select}{\mathsf{Select}}
\newcommand{\negl}{\mathsf{negl}}

\usepackage{bm}
\newcommand{\N}{\mathbb{N}}
\newcommand{\R}{\mathbb{R}}
\newcommand{\ms}[1]{\ensuremath{\mathsf{#1}}}
\newcommand{\pp}{\ms{pp}}  %
\newcommand{\db}{\ms{db}}  %
\newcommand{\edb}{\ms{edb}}  %
\newcommand{\Setup}{\ms{Setup}}
\newcommand{\Query}{\ms{Query}}
\newcommand{\Answer}{\ms{Answer}}
\newcommand{\Recover}{\ms{Recover}}
\newcommand{\TT}{{\scriptscriptstyle \mathsf{T}}}  %
\newcommand{\av}{\ensuremath{\mathbf{a}}}
\newcommand{\bv}{\ensuremath{\mathbf{b}}}
\newcommand{\cv}{\ensuremath{\mathbf{c}}}
\newcommand{\dv}{\ensuremath{\mathbf{d}}}
\newcommand{\ev}{\ensuremath{\mathbf{e}}}
\newcommand{\fv}{\ensuremath{\mathbf{f}}}
\newcommand{\gv}{\ensuremath{\mathbf{g}}}

\newcommand{\qv}{\ensuremath{\mathbf{q}}}
\newcommand{\rv}{\ensuremath{\mathbf{r}}}
\newcommand{\sv}{\ensuremath{\mathbf{s}}}
\newcommand{\tv}{\ensuremath{\mathbf{t}}}
\newcommand{\uv}{\ensuremath{\mathbf{u}}}
\newcommand{\vv}{\ensuremath{\mathbf{v}}}

\newcommand{\muv}{\ensuremath{\bm{\mu}}}
\newcommand{\Am}{\ensuremath{\mathbf{A}}}
\newcommand{\Bm}{\ensuremath{\mathbf{B}}}
\newcommand{\Cm}{\ensuremath{\mathbf{C}}}
\newcommand{\Dm}{\ensuremath{\mathbf{D}}}

\newcommand{\Gm}{\ensuremath{\mathbf{G}}}
\newcommand{\Hm}{\ensuremath{\mathbf{H}}}
\renewcommand{\Im}{\ensuremath{\mathbf{I}}}

\newcommand{\Tm}{\ensuremath{\mathbf{T}}}

\newcommand{\deq}{\mathrel{\mathop:}=}
\newcommand{\zo}{\ensuremath{\{0,1\}}}

\newcommand{\norm}[1]{\left\| #1 \right\|}

\newcommand{\floor}[1]{\left\lfloor #1 \right\rfloor}

\newcommand{\getsr}{%
  \mathrel{\vbox{\offinterlineskip\ialign{%
    \hfil##\hfil\cr
    $\scriptscriptstyle\normalfont\textsc{r}$\cr
    \noalign{\kern0.02ex}
    $\leftarrow$\cr
}}}}

\begin{document}

\date{}

\title{BevoDB: Subsecond Private Information Retrieval\\ on Multi-Terabyte Databases Without GPUs or Client Hints}

\author{Nitin Mathai       \\ UT Austin \\ \href{mailto:nitinm@utexas.edu}{\texttt{nitinm@utexas.edu}}  \and 
        Talia Q. Chen      \\ UT Austin \\ \href{mailto:taliac@utexas.edu}{\texttt{taliac@utexas.edu}}  \and 
        David J. Wu        \\ UT Austin \\ \href{mailto:dwu4@cs.utexas.edu}{\texttt{dwu4@cs.utexas.edu}} \and
        Vijay Chidambaram  \\ UT Austin \\ \href{mailto:vijayc@utexas.edu}{\texttt{vijayc@utexas.edu}}}

\pagestyle{plain}

\maketitle
\suppressfloats[t]

\begin{abstract}
Private information retrieval (PIR) allows clients to
retrieve records without revealing which records they
access. However, achieving both low latency and
communication at multi-terabyte scale remains challenging.
Existing approaches either incur substantial computation
or communication costs, or require client-side hints,
specialized hardware, or external non-colluding servers.

We present \sys, a distributed PIR system for commodity
CPUs. Its novel protocol, \protocol, combines bandwidth-efficient
database scanning, ciphertext packing, and logarithmic-depth
folding to achieve low communication without excessive
cryptographic computation or noise growth. \sys distributes
the database across CPU workers, which fold intermediate
results locally before encrypted aggregation, preserving
privacy across the entire database.

On a 16~TB database distributed across 32 CPU servers,
\sys achieves 952~ms end-to-end latency with 914~KB
of client--server communication, without client-side hints
or non-collusion assumptions.
We also demonstrate a practical application: browsers
can privately check whether a website's TLS certificate
appears in a public security log (256~GB), completing two such
lookups in under 120~ms.
\end{abstract}

\section{Introduction}
\label{sec:introduction}

\begin{figure}[t]
  \centering
  \includegraphics[width=0.45\textwidth]{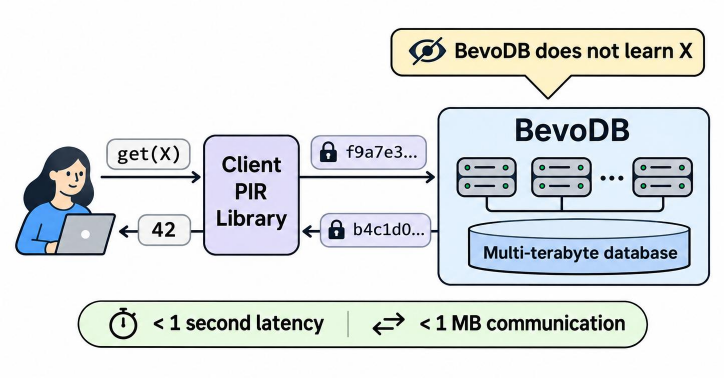}
  \vspace{-10pt}
  \caption{\textbf{\sys overview.}
Clients can privately retrieve data from a multi-terabyte
database distributed across commodity CPU servers, with
subsecond latency and under 1~MB of total communication.}
  \label{fig:intro}
\end{figure}

Looking up information can itself reveal sensitive details
about a user.
Contact discovery
exposes social relationships, URL-safety checks can reveal visited websites,
and blockchain queries disclose the accounts a wallet
accesses~\cite{hagen2022contact,kogan2021checklist,consensys2022rpc}.
Private information retrieval (PIR) allows a client to retrieve a record
without revealing which record it requested, even to the database
operator~\cite{chor95pir,kushilevitzOstrovsky97}.
PIR is already finding practical uses: Apple supports private information
lookups, while Truecaller uses PIR for live caller identification over a
directory containing billions of phone
numbers~\cite{appleHE2024,truecallerPIR2025}.

Yet, publicly documented application-facing PIR systems largely operate
on gigabyte-scale databases or partitions of larger datasets.
For example, the Ethereum Foundation reports private account lookups over a
16~GB database~\cite{ethereumReads2026}. Truecaller partitions its much
larger directory into shards, revealing the target shard to the service even
though PIR hides the record within that
shard~\cite{truecallerPIR2025}. Such designs make PIR deployable, but fall
short of hiding a lookup across the entire database. Research systems have
demonstrated terabyte-scale PIR under different assumptions, including
downloaded client-side hints or external non-colluding servers~\cite{escape26,pirex25}.

This work tackles the question: can we provide \emph{full-database privacy} at
multi-terabyte scale, without 
requiring additional trust assumptions or specialized hardware?
We target subsecond retrieval from multi-terabyte databases with under
1~MB of total client--server communication, using commodity CPUs.
Clients should not need database-dependent hints, and the service should run
within a single organization's infrastructure, without GPUs or independent
non-colluding operators~\cite{simplepir23,escape26,sandwichpir26,pirex25}.
Meeting these requirements simultaneously is difficult (\sref{sec:background}).
Protocols built
around a simple database scan make good use of memory bandwidth, but can
produce large encrypted responses~\cite{simplepir23,ypir24}.
Compressing those responses requires more expensive cryptographic
operations~\cite{ali2021tradeoffs,spiral22,reinspire26}.
Moreover, encrypted computations accumulate \emph{noise}; excessive noise
prevents correct decryption, while accommodating it through larger
cryptographic parameters increases computation and communication
costs~\cite{spiral22,reinspire26}.

At terabyte scale, hardware makes the problem even harder. Scanning a
16~TB database in one second requires at least 16~TB/s of aggregate
memory bandwidth, before any cryptographic processing. No single commodity
CPU machine can provide this bandwidth. Distributing the database across
machines can supply it, but routing a query to only the relevant machine
reveals the target shard. A practical design must therefore distribute the
\emph{entire private computation}, not just the data.

We present \sys, built around a simple systems insight:
different cryptographic operations are efficient on different data
representations, and their \emph{order} determines which hardware bottleneck
dominates. Its novel protocol, \protocol, combines three operations, 
\emph{scan}, \emph{pack}, and \emph{fold}, in an order chosen to best utilize
commodity CPUs (\sref{sec:protocol}). First, \emph{scanning} processes a compact
byte-oriented 
database using regular integer arithmetic, allowing the dominant full-database
pass to approach memory-bandwidth limits. This produces encrypted scalar
values, but returning all of them would be too expensive.
Second, \emph{packing} converts groups of these intermediate values into
polynomial ciphertexts, so that one subsequent cryptographic operation can
process many candidate values together. Third, \emph{folding} selects among
these packed ciphertexts under encryption, producing a small response.

Polynomial ciphertexts make encrypted
selection efficient, but are much larger and more expensive to process than
the compact representation used by the scan. Using them during the
full-database scan would inflate memory traffic; folding individual scalar
ciphertexts before packing would require far more encrypted operations;
and stopping after packing would leave a response that grows with database
width. By \emph{scanning first, packing only the much smaller intermediate
result, and folding last}, \protocol keeps the bandwidth-intensive stage
compact and confines expensive ciphertext operations to the data they can
compress. The resulting design simultaneously addresses memory traffic,
cryptographic computation, and communication.

Our closest protocol relative, ReInsPIRe~\cite{reinspire26}, also combines
efficient scanning with ciphertext packing, but uses Horner-style polynomial
evaluation for its final encrypted selection~\cite{inspire26}. This creates a
sequential
chain whose length grows with the number of packed candidates. A wider
database layout reduces the size of the encrypted row-selection query, but
increases the number of candidates, computation, and accumulated noise.
\protocol instead uses balanced Gentry--Halevi-style
folding~\cite{gentryHalevi2019,MCR21,spiral22}: independent selections
execute within each level, and the number of sequential rounds grows only
logarithmically with the number of candidates. Noise accumulates across
these levels rather than across a linear chain of candidates, making wider
layouts practical without proportionally increasing cryptographic
parameters. We additionally truncate folding selectors within the noise
budget to reduce query communication.

\sys then scales \protocol across commodity CPU machines
(\sref{sec:implementation}).
It partitions
the database into shards, but broadcasts the \emph{same encrypted query to
every worker}. Each worker scans its shard, packs the result, and performs
local folding before sending a compact encrypted intermediate result to a
coordinator. The coordinator completes the encrypted selection and returns
one small response. This organization exploits aggregate memory bandwidth
while limiting internal network traffic; crucially, the cluster acts as one
logical PIR server and does not reveal which shard contains the requested
record. All machines may belong to the same trust domain.

Hardware efficiency also depends on the implementation.
Our AVX-512 VNNI scan operates directly on database bytes
rather than widening the entire database to larger integers.
We parallelize scanning across CPU cores and place database
partitions and packing tables in NUMA-local memory, with
threads pinned near their data. Together, these optimizations
let the scan reach 645~GB/s on one server, 96\% of its
measured memory bandwidth. Combined with worker-local
folding, they make the distributed protocol limited primarily
by useful database scanning rather than cryptographic or
networking overhead.

Our evaluation demonstrates PIR at a scale \textbf{roughly three orders of
magnitude} larger than the publicly documented 16~GB application-facing
example above (\sref{sec:evaluation}).
On a \textbf{16~TB} database distributed across 32
commodity CPU servers, \sys achieves \textbf{952~ms end-to-end latency}
with only \textbf{914~KB of total client--server communication}.
Increasing both the database size and server count by 32$\times$ raises
server latency by just 2\%; conversely, distributing a fixed 1~TB
database across 16 rather than two servers reduces server time from
929 to 138~ms (6.7$\times$). Our parameters support databases of up to
256~TB under our correctness analysis, with communication still under 1~MB
(1{,}014~KB).

We also demonstrate a practical application: private Signed 
Certificate Timestamp (SCT) auditing. When a browser visits a website, it 
receives the site's TLS certificate along with SCTs. Each SCT is a promise from a public Certificate Transparency (CT) log to publish that certificate. Browsers can query these logs to verify that they contain the website's certificate, but a direct lookup reveals which website the user 
visited~\cite{rfc6962,meiklejohn22sct}. We build a
general-purpose key--value layer over \protocol to query
certificate hashes privately, and evaluate the workload
using data from Google and Cloudflare CT logs, demonstrating private SCT
auditing in less than 120 ms. 
As newer Static CT logs shorten their maximum merge delay
to one minute~\cite{chromeCTLogPolicy,appleCTLogPolicy},
timely private checks become more useful. Unlike prior
approaches that optimize the database representation
specifically for CT auditing~\cite{heimberger25sct},
this application uses the same underlying PIR protocol
as our other experiments.

This paper makes three contributions:
\begin{compactitem}
  \item \textbf{A hardware-aligned PIR protocol.} We develop \protocol,
  composing bandwidth-efficient scanning, ciphertext packing, and
  logarithmic-depth folding to control memory traffic, cryptographic
  computation, communication, and noise growth. (\sref{sec:protocol})
  \item \textbf{Distributed PIR with full-database privacy.} We design
  \sys to process one private lookup across commodity CPU servers,
  aggregating encrypted results without exposing the target shard or
  requiring non-colluding operators. (\sref{sec:implementation})
  \item \textbf{Multi-terabyte evaluation and application.} We demonstrate
  subsecond, sub-megabyte retrieval at 16~TB, characterize scale-out
  performance, and evaluate private Certificate Transparency
  lookups. (\sref{sec:evaluation}) 
\end{compactitem}

\section{Background and Motivation}
\label{sec:background}

We introduce PIR and its cryptographic building blocks,
then discuss the
deployment requirements of
practical PIR systems,
and explain why achieving these requirements
simultaneously at multi-terabyte scale is challenging.

\subsection{Private Retrieval, by Example}
\label{sec:background-example}

Consider a server storing eight records, numbered 0 through 7. A client
wants record 5, whose value is 31, without revealing which record it
requested. An ordinary lookup sends the index 5 to the server; a
\emph{private information retrieval} (PIR) protocol instead lets the
server compute a response from an encrypted query, such that only the
client learns the requested value. In \emph{single-server computational
PIR}, privacy rests on cryptographic assumptions rather than on two or
more non-colluding operators. The single logical server may still
consist of many machines under one operator's control.

A useful starting point is to arrange the records in a matrix:
\begin{equation}
\label{eq:background-db}
D = \begin{bmatrix}
10 & 11 \\
20 & 21 \\
30 & \boxed{31} \\
40 & 41
\end{bmatrix}.
\end{equation}
The desired record is in row 2, column 1 (counting from zero). The
client creates a \emph{one-hot} row selector $\mathbf e=[0,0,1,0]$,
encrypts it, and sends the encrypted selector to the server. Using
additively homomorphic encryption, the server evaluates a
vector--matrix product over ciphertexts:
\begin{equation}
\label{eq:background-selection}
\mathsf{Enc}(\mathbf e)\cdot D
\;\longrightarrow\;
\begin{bmatrix}
\mathsf{Enc}(30) & \mathsf{Enc}(31)
\end{bmatrix}.
\end{equation}
Here $\mathsf{Enc}(31)$ means a ciphertext encrypting 31; the server
cannot read the intermediate values. The client decrypts the response
and takes the entry at column 1. The server learns neither the selected
row (which was encrypted) nor the column (which the client selects
locally). This simple construction
exposes the problem: retrieving \emph{one} record requires
\emph{four} encrypted query entries and produces \emph{two} encrypted
results. With larger databases, communication
can dominate unless the protocol compresses the query and response.

\subsection{The Cryptographic Building Blocks}
\label{sec:background-crypto}

\vheading{Learning with errors (LWE).} The encrypted selector above can be
implemented using LWE-based encryption~\cite{regev09}. Informally, LWE
hides a message by combining it with secret linear map and a small
amount of random noise. Its useful property here is that a server can
add ciphertexts and multiply them by \emph{public} numbers without
knowing the encrypted values. This is enough to compute the encrypted
vector--matrix product in \cref{eq:background-selection}. Noise grows
with homomorphic operations, so protocols must also ensure that the
client can decrypt the final result correctly.

\vheading{Rings and ring-LWE (RLWE).} A \emph{ring} is a set in which
addition, subtraction, and multiplication are defined. RLWE uses a ring
of polynomials, typically $R_q=\mathbb Z_q[x]/(x^n+1)$ where $n$ is a power of two. Coefficients
are reduced modulo $q$, and powers of $x$ are reduced using $x^n=-1$.
For $n=2$, the two values in our intermediate response can be viewed
as the coefficients of one polynomial, $30+31x$. RLWE encrypts such polynomials, giving a
ciphertext a structured representation that can hold multiple values.
Polynomial arithmetic also admits efficient implementations. Importantly,
placing \emph{already encrypted} values into one RLWE ciphertext
requires an additional homomorphic \emph{packing} procedure; it is not
just concatenation.

\vheading{Encrypted selection.} Additive homomorphism alone does not
support multiplication of two encrypted values. An important additional
operation is the \emph{external product}~\cite{CGGI18,CGGI20}, which can
multiply an RLWE ciphertext by a bit encrypted using the
Gentry--Sahai--Waters (GSW) scheme~\cite{gsw13}. This allows the server
to select between encrypted candidates without learning which was chosen.

\subsection{Keeping Queries and Responses Small}
\label{sec:background-communication}

We describe two techniques for reducing the size of encrypted responses.

\vheading{Packing combines values.} Rather than sending separate
LWE ciphertexts, the server can \emph{pack} them into fewer RLWE
ciphertexts, ideally one encrypting the polynomial
$30+31x$. After decryption, the client extracts the
coefficient of $x$, which is 31. Packing reduces the number of
ciphertexts sent, but costs additional computation (such as
automorphisms and key switching) to transform and combine ciphertexts.
Multiple works have developed efficient LWE-to-RLWE packing for PIR
responses~\cite{ypir24,inspire26,reinspire26}.

\vheading{Folding selects values.} Another approach is to perform the
remaining selection on the server under encryption. Conceptually, to
select between candidates $u$ and $v$ using a secret bit $b$, the
server computes $(1-b)u+bv$. For our two intermediate values,
the desired record is in column 1, so an encrypted bit $b=1$ chooses
31 from $(30,31)$. With more columns, the server repeats this
\emph{folding} step, using one encrypted bit of the column index per
round: with four columns, for example, two rounds reduce four encrypted
candidates to one. The bit values
are shown here only to explain the result: the server manipulates
ciphertexts and does not learn them. GSW-style operations enable these
conditional selections~\cite{gentryHalevi2019,MCR21,spiral22}. Folding shrinks the response
but performs additional cryptographic work on the server.

\vheading{Why pack before folding?}
Without packing, folding operates on individual
LWE ciphertexts, each encrypting a scalar value.
This requires expensive homomorphic operations
on many separate ciphertexts. Packing converts
these ciphertexts into RLWE ciphertexts whose
polynomial coefficients represent multiple values.
Folding can then operate on many encrypted values
together, amortizing the cost of each operation.

The tradeoff is that polynomial-based encrypted
representations require additional space and
computation compared with compact plaintext
integers. Using such representations throughout
the database scan would increase memory traffic,
undermining its efficiency.

\vheading{Folding controls noise growth.}
An important consideration in homomorphic encryption is
\emph{noise}: encrypted values contain a small amount of
noise that grows as computations are performed on them.
Different methods of combining encrypted values have
different noise characteristics.
Horner-style homomorphic polynomial evaluation
performs a sequential chain of multiplications,
accumulating ciphertext noise at each
step~\cite{inspire26}. In contrast, tree-based
folding requires only logarithmically many
sequential selection operations~\cite{spiral22},
limiting the depth over which noise accumulates.
This distinction becomes important for large databases,
where the number of encrypted candidates can be large.
Controlling noise growth allows PIR protocols to use
smaller cryptographic parameters, reducing both query
latency and communication costs.

\subsection{Deployment Requirements for PIR}
\label{sec:background-deployment}

PIR has practical applications in private caller
identification~\cite{appleHE2024,truecallerPIR2025},
DNS lookups~\cite{dnspir2026}, and private retrieval
of machine-learning embeddings~\cite{lam2023gpudpf}.
These applications motivate interactive retrieval
from large databases with low communication costs.
Practical deployment requires balancing several constraints:
\begin{compactitem}
    \item \textbf{Low latency and communication.}
    Interactive applications require low query latency and
    small client uploads and downloads, even as database
    sizes grow to terabytes.

    \item \textbf{No client-side hints or persistent per-client state.}
    Some protocols require clients to download and maintain
    database-dependent hints. For example, SimplePIR requires
    a 724~MB offline download for a 32~GB database in one
    evaluated configuration~\cite{ypir24}.
    Other schemes require client-specific evaluation keys,
    which the server must either retain for each client or
    receive with the query~\cite{ypir24,CR25}.
    These are distinct costs, but both complicate clients
    and deployment at scale.

    \item \textbf{No non-collusion assumptions.}
    Schemes requiring independent, non-colluding operators
    impose trust and operational assumptions that may be
    undesirable for services run by one organization.
    For example, prior work on private model-embedding
    retrieval uses a two-server construction~\cite{lam2023gpudpf}.

    \item \textbf{Commodity hardware.}
    GPU-based schemes can provide high throughput but require
    specialized accelerators~\cite{sandwichpir26}. CPU-only systems can use
    conventional servers and add machines to scale memory bandwidth.
\end{compactitem}

\vheading{Different preprocessing models.}
It is important to distinguish three deployment models.
\emph{Client-hint schemes}, such as SimplePIR, FrodoPIR, and
ESCAPE~\cite{simplepir23,DPC23,escape26}, use offline communication
to give clients database-dependent material that accelerates
subsequent queries. \emph{Client-specific evaluation material}
is different: schemes such as SealPIR, MulPIR, OnionPIR, Spiral, Respire, and
OnionPIRv2~\cite{ACLS18,ali2021tradeoffs,MCR21,spiral22,respire24,CR25}
use query-expansion or key-switching material associated
with a client.
Finally, \emph{server-only preprocessing} permits the
operator to precompute database-dependent tables without
requiring a database hint on the client or persistent
client-specific state. Protocols in this setting include
XPIR, YPIR, VIA, InsPIRe, and ReInsPIRe~\cite{MBFK16,ypir24,LWZ26,inspire26,reinspire26}.
VIA-C, a separate variant of VIA, permits offline
communication to obtain substantially smaller online
messages~\cite{LWZ26}.

\subsection{The Challenge of Scaling Practical PIR}
\label{sec:background-scale}

\begin{table}[t]
  \centering
  \footnotesize
  \setlength{\tabcolsep}{2.5pt}
  \renewcommand{\arraystretch}{1.14}
  \begin{tabularx}{\columnwidth}{@{}
      >{\raggedright\arraybackslash}X
      >{\centering\arraybackslash}p{29pt}
      >{\centering\arraybackslash}p{32pt}
      >{\centering\arraybackslash}p{31pt}
      >{\centering\arraybackslash}p{30pt}
      >{\centering\arraybackslash}p{36pt}
    @{}}
    \toprule
    \textbf{Scheme} &
    \shortstack{\textbf{Online}\\\textbf{comm.}} &
    \shortstack{\textbf{Client}\\\textbf{Setup}} &
    \textbf{HW} &
    \shortstack{\textbf{Single}\\\textbf{server}} &
    \shortstack{\textbf{$<\!1$ s}\\\textbf{$\geq\!1$ TB}} \\
    \midrule
    \multicolumn{6}{@{}l}{\emph{No offline client communication}} \\
    YPIR~\cite{ypir24}
      & M & None & CPU & \vcheck & \vcross \\
    VIA~\cite{LWZ26}
      & L & None & CPU & \vcheck & \vcross \\
    InsPIRe~\cite{inspire26}, ReInsPIRe~\cite{reinspire26}
      & M & None & CPU & \vcheck & \vcross \\
    AltoPIR~\cite{altopir26}
      & L & None & CPU (AMX) & \vcheck & \vcross \\
    \midrule
    \multicolumn{6}{@{}l}{\emph{Offline client-specific setup}} \\
    Spiral~\cite{spiral22}, Respire~\cite{respire24}
      & L & Key & CPU & \vcheck & \vcross \\
    OnionPIRv2~\cite{CR25}
      & L & Key & CPU & \vcheck & \vcross \\
    VIA-C~\cite{LWZ26}
      & L & Offline & CPU & \vcheck & \vcross \\
    \midrule
    \multicolumn{6}{@{}l}{\emph{Client-side database hints}} \\
    SimplePIR~\cite{simplepir23}
      & M & Hint & CPU & \vcheck & \vcross \\
    ESCAPE~\cite{escape26}
      & L & Hint & CPU & \vcheck & \vcheck \\
    \midrule
    \multicolumn{6}{@{}l}{\emph{Non-colluding servers}} \\
    Pirex~\cite{pirex25}
      & L & Hint & CPU & \vcross & \vcheck \\
    \midrule
    \textbf{This work}
      & L & None & CPU & \vcheck & \vcheck \\
    \bottomrule
  \end{tabularx}
  \vspace{2pt}
  \caption{\textbf{Representative PIR designs and deployment assumptions.}
  Online communication is client upload plus download for databases larger
  than 32~GB, excluding reusable offline setup: L $\leq$1~MB, M $>$1~MB.
  Client setup is None, Key (per-client evaluation keys the server must store), Offline (other offline
  communication), or Hint (a downloaded, database-dependent hint).
  A scheme is single server if the database
  is hosted on a single (logical) server and security does \emph{not} rely on
  non-colluding servers.
  The final column indicates whether subsecond retrieval from a database
  of at least 1~TB has been demonstrated.}
  \label{tbl:pir-comparison}
\end{table}

\paragraph{Balancing computation and communication.}
PIR protocols trade server computation for communication:
efficient scanning incurs larger responses, while packing
and encrypted selection reduce communication at additional
computational cost~\cite{simplepir23,ypir24,spiral22}.
Some schemes achieve low communication using client
hints~\cite{escape26}, non-colluding servers~\cite{pirex25},
or GPUs~\cite{sandwichpir26}.
Hintless, CPU-based schemes such as VIA, InsPIRe, and
ReInsPIRe achieve low communication, but have not
demonstrated subsecond retrieval at multi-terabyte
scale~\cite{LWZ26,inspire26,reinspire26}.
Achieving all these properties simultaneously remains
challenging.

Reducing communication also introduces a cryptographic
challenge: noise growth. Packing and encrypted selection
can increase noise in intermediate ciphertexts, potentially
requiring larger cryptographic parameters to ensure correct
decryption. These larger parameters increase both computation
and communication costs. Thus, the choice and ordering of
cryptographic operations are critical to achieving low
latency and communication simultaneously.

\vheading{Memory bandwidth at terabyte scale.}
For scan-based PIR, each query must process the
entire database, requiring aggregate memory
bandwidth proportional to database size.
Commodity CPU servers cannot individually deliver
the bandwidth needed for subsecond retrieval at
multi-terabyte scale, making distribution necessary.
GPUs provide higher
bandwidth but introduce accelerator and memory-capacity
requirements.

\vheading{Privacy and aggregation across machines.}
A distributed PIR system cannot simply route a lookup
to the partition holding the desired record: that would
reveal the target partition. Instead, all partitions must
participate in one logical private lookup, even if all
machines are controlled by the same operator and can
collude. Sending each worker's complete encrypted answer
to the client would make response communication grow
with the worker count. Combining worker results within
the operator's cluster avoids this client-side growth, but
introduces query fan-out, inter-worker traffic, and
aggregation latency.

Table~\ref{tbl:pir-comparison} summarizes these
tradeoffs. Existing systems achieve terabyte-scale
PIR using GPUs~\cite{sandwichpir26}, client-side
hints~\cite{escape26}, or non-colluding
servers~\cite{pirex25}.
The resulting question is whether we can
combine memory-bandwidth-efficient scanning with
low client communication and controlled noise growth,
while distributing private retrieval across CPU servers
without prohibitive coordination and aggregation costs.

\section{A Communication-Efficient PIR Protocol}
\label{sec:protocol}

We present \protocol, a novel PIR protocol that achieves three properties: 1) it
can scale to large multi-terabyte databases, 2) it has low query latency
(sub-second), 3) it has low communication costs (less than 1 MB). \protocol
achieves these properties on commodity CPUs, without requiring external
non-colluding servers, and without requiring clients to download large hints. No
prior PIR protocol has achieved these combination of properties.    

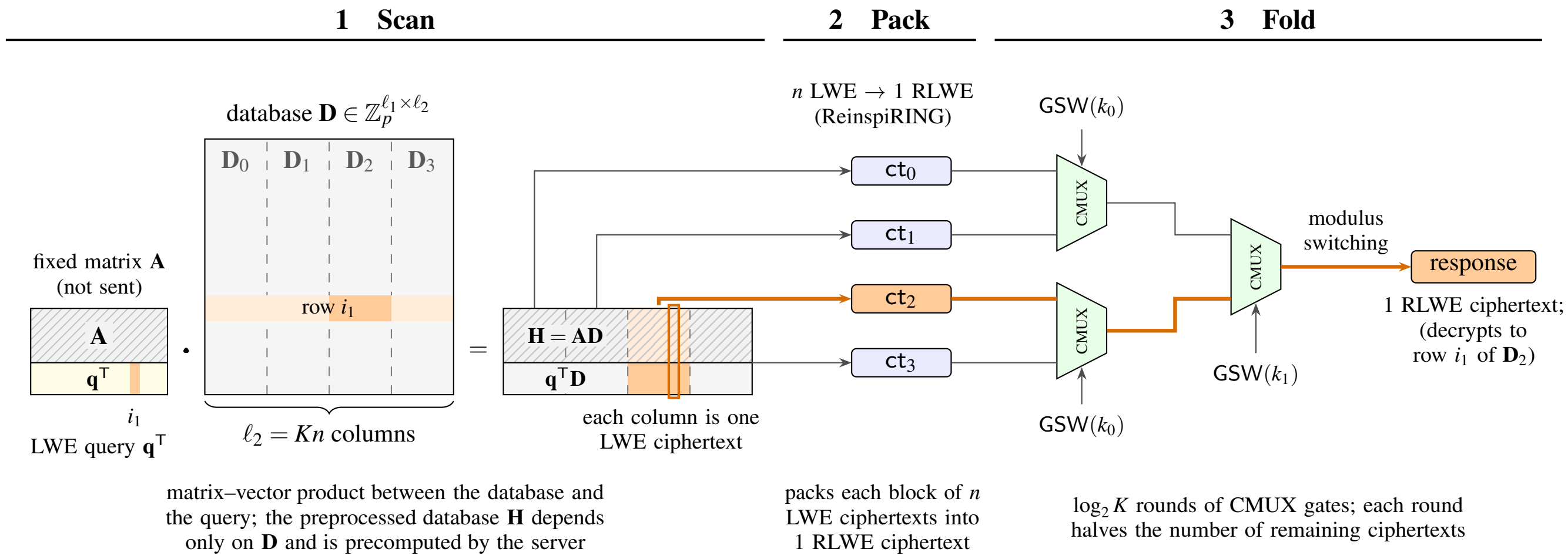
\begin{figure*}[t]
\centering
\begin{tikzpicture}[x=1.4cm, y=0.72cm, font=\footnotesize,
    >={Stealth[length=4pt]},
    hlfill/.style={fill=orange!40},
    hlwire/.style={draw=orange!85!black, line width=1.2pt},
    wire/.style={draw=black!70},
    note/.style={font=\scriptsize, align=center, text width=#1},
    stage/.style={font=\small\bfseries},
    fixed/.style={pattern=north east lines, pattern color=gray!45},
  ]
  \newcommand{\cmux}[2]{%
    \draw[fill=green!10] ({#1-0.2},{#2+0.75}) -- ({#1+0.2},{#2+0.35})
      -- ({#1+0.2},{#2-0.35}) -- ({#1-0.2},{#2-0.75}) -- cycle;
    \node[font=\tiny, rotate=90] at (#1,#2) {CMUX};}

  \foreach \xa/\xb/\name in {-0.2/5.9/1\quad Scan, 6.05/7.6/2\quad Pack,
                             7.75/12.15/3\quad Fold} {
    \draw[thick] (\xa,5.55) -- (\xb,5.55);
    \node[stage, above] at ({(\xa+\xb)/2},5.55) {\name};
  }

  \begin{scope}[shift={(0,0.35)}]
  \fill[gray!10] (0,0.15) rectangle (1.1,1.0);
  \fill[fixed] (0,0.15) rectangle (1.1,1.0);
  \node[fill=gray!10, inner sep=1.5pt] at (0.55,0.575) {$\Am$};
  \fill[yellow!12] (0,-0.35) rectangle (1.1,0.15);
  \fill[hlfill] (0.8,-0.35) rectangle (0.88,0.15);
  \node[font=\scriptsize] at (0.55,-0.1) {$\qv^\TT$};
  \draw (0,0.15) -- (1.1,0.15);
  \draw (0,-0.35) rectangle (1.1,1.0);
  \node[note=1.7cm, above] at (0.55,1.0)
    {fixed matrix $\Am$\\(not sent)};
  \node[below=1pt, font=\scriptsize] at (0.84,-0.35) {$i_1$};
  \node[note=1.7cm, below] at (0.55,-0.8)
    {LWE query $\qv^\TT$};
  \node at (1.25,0.325) {\large$\boldsymbol{\cdot}$};
  \end{scope}

  \fill[gray!8] (1.4,0) rectangle (3.4,4);
  \foreach \x in {1.9,2.4,2.9} \draw[dashed, gray] (\x,0) -- (\x,4);
  \fill[orange!15] (1.4,1.15) rectangle (3.4,1.55);
  \fill[hlfill] (2.4,1.15) rectangle (2.9,1.55);
  \draw (1.4,0) rectangle (3.4,4);
  \foreach \k/\x in {0/1.65,1/2.15,2/2.65,3/3.15}
    \node[gray!70!black] at (\x,3.65) {$\Dm_{\k}$};
  \node[font=\scriptsize] at (2.4,1.35) {row $i_1$};
  \node[above] at (2.4,4.0) {database $\Dm \in \Z_p^{\ell_1 \times \ell_2}$};
  \draw[decorate, decoration={brace, mirror, amplitude=4pt}]
    (1.4,-0.1) -- (3.4,-0.1) node[midway, below=4pt] {$\ell_2 = Kn$ columns};

  \begin{scope}[shift={(0,0.35)}]
  \node at (3.6,0.325) {$=$};
  \fill[gray!10] (3.8,0.15) rectangle (5.8,1.0);
  \fill[orange!15] (4.8,0.15) rectangle (5.3,1.0);
  \fill[fixed] (3.8,0.15) rectangle (5.8,1.0);
  \fill[gray!8] (3.8,-0.35) rectangle (5.8,0.15);
  \fill[hlfill] (4.8,-0.35) rectangle (5.3,0.15);
  \foreach \x in {4.3,4.8,5.3} \draw[dashed, gray] (\x,-0.35) -- (\x,1.0);
  \draw (3.8,0.15) -- (5.8,0.15);
  \draw (3.8,-0.35) rectangle (5.8,1.0);
  \node[font=\scriptsize, fill=gray!8, inner sep=1pt] at (4.3,-0.1) {$\qv^\TT \Dm$};
  \node[font=\scriptsize, fill=gray!10, inner sep=1pt] at (4.3,0.575) {$\Hm = \Am\Dm$};
  \draw[orange!85!black, thick] (5.13,-0.4) rectangle (5.21,1.05);
  \node[note=2.0cm, below] at (5.15,-0.4) {each column is one\\LWE ciphertext};
  \end{scope}

  \foreach \k/\x/\y in {0/4.05/3.5,1/4.55/2.5} {
    \draw[->, wire] (\x,1.35) -- (\x,\y) -- (6.6,\y);
    \draw[fill=blue!8, rounded corners=1.5pt]
      (6.6,{\y-0.22}) rectangle (7.4,{\y+0.22});
    \node at (7.0,\y) {$\mathsf{ct}_{\k}$};
  }
  \draw[->, wire] (5.8,0.5) -- (6.6,0.5);
  \draw[fill=blue!8, rounded corners=1.5pt] (6.6,0.28) rectangle (7.4,0.72);
  \node at (7.0,0.5) {$\mathsf{ct}_3$};
  \draw[->, hlwire] (5.05,1.4) -- (5.05,1.5) -- (6.6,1.5);
  \draw[fill=orange!40, rounded corners=1.5pt] (6.6,1.28) rectangle (7.4,1.72);
  \node at (7.0,1.5) {$\mathsf{ct}_2$};
  \node[note=2.1cm, above] at (6.85,4.0) {$n$ LWE $\to$ 1 RLWE\\(ReinspiRING)};

  \cmux{8.45}{3.0}
  \cmux{8.45}{1.0}
  \draw[wire] (7.4,3.5) -- (8.25,3.5);
  \draw[wire] (7.4,2.5) -- (8.25,2.5);
  \draw[hlwire] (7.4,1.5) -- (8.25,1.5);
  \draw[wire] (7.4,0.5) -- (8.25,0.5);
  \draw[->, wire] (8.45,4.15) node[above, font=\scriptsize] {$\mathsf{GSW}(k_0)$}
    -- (8.45,3.57);
  \draw[->, wire] (8.45,-0.15) node[below, font=\scriptsize] {$\mathsf{GSW}(k_0)$}
    -- (8.45,0.43);

  \cmux{9.85}{2.0}
  \draw[wire] (8.65,3.0) -- (9.2,3.0) -- (9.2,2.5) -- (9.65,2.5);
  \draw[hlwire] (8.65,1.0) -- (9.2,1.0) -- (9.2,1.5) -- (9.65,1.5);
  \draw[->, wire] (9.85,0.65) node[below, font=\scriptsize] {$\mathsf{GSW}(k_1)$}
    -- (9.85,1.43);

  \draw[->, hlwire] (10.05,2.0) -- (11.1,2.0)
    node[midway, above, font=\scriptsize, text=black, align=center] {modulus\\switching};
  \draw[fill=orange!40, rounded corners=1.5pt] (11.1,1.75) rectangle (12.1,2.25);
  \node at (11.6,2.0) {response};
  \node[note=2.0cm, below] at (11.6,1.7) {1 RLWE ciphertext;\\(decrypts to\\row $i_1$ of $\Dm_2$)};

  \node[note=6.4cm] at (2.85,-1.95)
    {matrix--vector product between the database and the query;
     the preprocessed database $\Hm$ depends only on $\Dm$ and is precomputed by the server};
  \node[note=2.2cm] at (6.85,-1.95)
    {packs each block of $n$ LWE ciphertexts into 1 RLWE ciphertext};
  \node[note=4.6cm] at (9.95,-1.95)
    {$\log_2 K$ rounds of CMUX gates; each round halves the number of remaining ciphertexts};
\end{tikzpicture}
\caption{The three stages of \protocol on a database $\Dm \in \Z_p^{\ell_1 \times \ell_2}$.
  (1) \emph{Scan:} First, the server computes the matrix--vector product between the client's query
  vector $\qv^\TT \in \Z_{\qscan}^{\ell_1}$ and the database $\Dm \in \Z_p^{\ell_1 \times \ell_2}$
  ({\`a} la SimplePIR~\cite{simplepir23}). The query vector encrypts a one-hot encoding of
  the row $i_1 \in [\ell_1]$ that contains the client's record.
  In an offline phase, the server computes the preprocessed database
  $\Hm = \Am \Dm$.
  (2) \emph{Pack:} Next, the server packs each group of
  $n$ LWE ciphertexts into a single RLWE ciphertext ({\`a} la ReinspiRING~\cite{reinspire26}).
  This yields a collection of $\ell_2 / n = K$ RLWE ciphertexts.
  (3) \emph{Fold:} Finally, the server uses $\log K$ fold operations to select
  the RLWE ciphertext that encrypts the client's record. Each fold operation is a controlled
  multiplexer (CMUX) operation between a pair of RLWE ciphertexts and a
  GSW encryption of a selector bit (sent as part of the query).
  In the above example, $K = 4$, and we illustrate the process for retrieving
  row~$i_1$ of block~$\Dm_2$ of the database.}
\label{fig:protocol-overview}
\end{figure*}

\protocol builds on the observation that \emph{different
stages of PIR benefit from different cryptographic
primitives}.
\protocol is a \textbf{novel combination} of three existing cryptographic techniques, a
bandwidth-efficient scan, ciphertext packing, and encrypted folding, in
an order that makes each stage efficient. The scan operates on a compact
database representation, while packing converts its encrypted output into
a representation on which folding is much cheaper. Folding then reduces
the number of ciphertexts returned to the client. The key is to avoid the
cost of polynomial ciphertext operations while scanning the entire
database, but exploit their efficiency when processing the much smaller
intermediate result. \Cref{fig:protocol-overview} illustrates the
three stages. We present the overview below, and leave the detailed protocol
construction and correctness arguments to \cref{sec:appendix}. 

\vheading{Protocol overview and key insight.}
Similar to many prior
protocols~\cite{ypir24,inspire26,sandwichpir26,reinspire26}, 
\protocol combines a bandwidth-efficient
matrix-vector scan with LWE-to-RLWE packing,
allowing the expensive database scan to operate
on a compact representation while producing
a small number of packed ciphertexts. The main difference is that \protocol then applies
Gentry-Halevi-style folding~\cite{gentryHalevi2019,MCR21,spiral22} to the packed ciphertexts
to compress the response. The final step is critical to achieving small query size.
Prior works typically arrange the database as a square and the
query size and the response size scaled with the height and the width of the
database, respectively. 
As such, these schemes typically achieve communication cost that is proportional
to the square root of the database size.
With folding, the query
size scales with the height of the database and \emph{logarithmically} with the width. This enables
scaling to larger databases with minimal additional communication overhead.
We illustrate our approach in \cref{fig:protocol-overview}.

\vheading{Difference from ReInsPIRe.}
Our scheme shares similarities with the ReInsPIRe protocol~\cite{reinspire26},
which follows 
a similar design. The key departure from ReInsPIRe is in the final
folding step. ReInsPIRe uses homomorphic
polynomial evaluation based on Horner's method,
which introduces a sequential dependency chain
whose length grows with the number of packed
ciphertexts. This becomes increasingly expensive
as database size grows.

Instead, \protocol performs selection using a
balanced tree of homomorphic folding operations.
Each level halves the number of remaining
candidates, reducing the sequential depth
from linear to logarithmic in the number of
candidates. The operations within each level
can be executed independently. By combining
bandwidth-efficient scanning, efficient packing,
and logarithmic-depth folding, \protocol enables
low-latency private retrieval over much larger
databases without significantly increasing query size or response size.

\paragraph{Scan: use memory bandwidth efficiently.}
We represent the database as a matrix with $\ell_1$ rows and $\ell_2$ columns. The
client encrypts a selection of one row, and the server computes a
vector--matrix product with the database, following SimplePIR~\cite{simplepir23}.
The result is a collection of $\ell_2$ encrypted scalar values containing the
selected row. Importantly, the database remains in a compact integer
representation, so this stage consists primarily of regular arithmetic
and sequential memory accesses. The server can precompute database-dependent
information used by the scan; this information remains on the server
and does not require a client-side hint.

\paragraph{Pack: change representation after the scan.}
Folding all $\ell_2$ scalar ciphertexts individually would require many
expensive encrypted operations. Instead, following the ring-packing
construction of ReInsPIRe~\cite{reinspire26}, \protocol packs groups of
$n$ scalar ciphertexts into polynomial (RLWE) ciphertexts, each holding
$n$ encrypted values. \protocol uses $n=2048$. Thus, packing
reduces the number of ciphertexts entering the final stage from $\ell_2$ to
$K=\ell_2/n$. A polynomial-ciphertext operation can then process many
candidate values together. This representation costs extra computation
and temporary space, but we pay that cost only on the scan output, not
on the much larger plaintext database.

\paragraph{Fold: reduce communication without accumulating candidate noise.}
The client also encrypts the bits selecting the desired packed block.
Using Gentry--Halevi-style folding~\cite{gentryHalevi2019,MCR21,spiral22},
\protocol repeatedly selects between pairs of polynomial ciphertexts.
Each round halves the number of remaining candidates, and the
selections within a round can run in parallel. With $K$ packed candidates, folding takes $\log_2 K$ sequential rounds.
Each folding step adds a fresh error term whose size does not
depend on the noise in either input ciphertext, so after
$\log_2 K$ rounds, the noise in the output ciphertext is
that of a single
input ciphertext together with the additive noise from 
the $\log_2 K$ sequential rounds.
In contrast, the Horner-style selection in
ReInsPIRe~\cite{reinspire26} accumulates the noise of every
input ciphertext together with one external-product error term
per candidate. Its noise grows with the total number of
packed candidates. This procedure
would then require using larger lattice
parameters or using a narrower database layout
(more rows and fewer
columns), which in turn requires a larger
row-selection query.

\begin{table}[t]
  \centering
  \small
  \begin{tabularx}{\columnwidth}{@{}lXc@{}}
    \toprule
    & \textbf{Component} & \textbf{Cost} \\
    \midrule
    \multirow{2}{*}{\textbf{Offline}}
      & Preprocessing work    & $O(R C)$ \\
      & Packing tables        & $O(C)$ \\
    \midrule
    \multirow{3}{*}{\textbf{Online}}
      & Scan                  & $O(R C)$ \\
      & Pack                  & $O(C)$ \\
      & Fold                  & $O(C)$, depth $O(\log C)$ \\
    \midrule
    \multirow{2}{*}{\textbf{Coordinator}}
      & Networking            & $O(W)$ messages \\
      & Fold                  & $O(W)$, depth $O(\log W)$ \\
    \midrule
    \multirow{4}{*}{\textbf{Communication}}
      & Scan query            & $O(R)$ \\
      & Packing keys          & $O(1)$ \\
      & Fold selectors        & $O(\log C)$ \\
      & Response              & $O(1)$ \\
    \bottomrule
  \end{tabularx}
  \caption{\textbf{How each part of \protocol scales} for a database of
    $R (=\ell_1)$ rows and  $C (=\ell_2)$ columns, with ring dimension $n$
    fixed. 
    With $W$ workers, each worker holds an $R \times C'$ shard,
    where $C' = C/W$. Each worker's offline and online costs
    are those above with $C'$ in place of $C$. Query and response sizes
    do not depend on $W$.}
  \label{tab:asymptotics}
\end{table}

\paragraph{Communication and design tradeoffs.}
The client sends an encrypted row selector, a packing key, and a small
number of encrypted folding selectors. Increasing the number of rows (while
keeping the size of the database constant)
reduces the number of columns, and hence the number of packed candidates,
but enlarges the row-selection query and changes the scan's noise budget.
The choice of layout therefore balances scan performance, query size,
and cryptographic noise. The folding selectors grow only with the number
of folding rounds, while the final response contains a small, fixed
number of polynomial ciphertexts. Our implementation can omit a few
folding rounds and return several ciphertexts, from which the client
selects locally. The current parameter set performs every round and
returns a single ciphertext. We further reduce selector communication
by rounding transmitted ciphertext coefficients, subject to the
noise budget (for correctness).

\paragraph{Asymptotic costs.}
Table~\ref{tab:asymptotics} summarizes \protocol's costs for
a database with $R$ rows and $C$ columns, assuming a
fixed ring dimension. Client communication consists of
an $O(R)$ scan query, $O(\log C)$ folding selectors,
constant-size packing keys, and a constant-size response.
On the server, scanning requires $O(RC)$ work, while
packing and folding require $O(C)$ work each. Importantly,
folding has only $O(\log C)$ sequential depth, allowing
independent operations to execute in parallel.
With $W$ workers, each processes $C/W$ columns, reducing
the dominant scan work per worker to $O(RC/W)$.
The coordinator performs $O(W)$ aggregation work with
$O(\log W)$ folding depth. Thus, distributing \protocol
reduces per-worker computation without increasing client
communication, at the cost of additional internal
networking and aggregation.

\paragraph{Optimization: compact folding selectors.}
The encrypted selectors used during folding account
for a substantial fraction of client communication.
We reduce their size using an approximate gadget
decomposition~\cite{CGGI16,CGM19,CGGI20} that rounds away
the least significant bits of the input.
This reduces the amount of selector
data transmitted by approximately half, at the
cost of additional approximation error during
folding. Because \protocol limits noise accumulation
across folding levels, it can accommodate this
additional error within its correctness budget.
For our 16~TB configuration, this optimization
reduces selector communication from 800~KB
to 400~KB.

\paragraph{Security and correctness.}
\protocol hides both the row selected during scanning and the packed
block selected during folding. The privacy guarantee is for one logical
server: all workers may share their query messages and intermediate
states without learning the selected record. The implementation uses
different arithmetic moduli for scan, packing, and folding, but derives
the corresponding query components from a common underlying RLWE setting
using reduction or modulus switching. Our formal analysis states the
required key-dependent (circular) RLWE assumption, proves query privacy,
and bounds decryption failure, including noise from packing, folding,
and rounding. We defer the formal construction, parameter derivations,
and proofs to \cref{sec:appendix}. 

\section{Implementation and Distributed Execution}
\label{sec:implementation}

\begin{figure}[t]
  \centering
  \resizebox{\columnwidth}{!}{\begin{tikzpicture}[
  x=1cm,y=1cm,
  font=\sffamily\scriptsize,
  >=Stealth,
  line cap=round,
  edge/.style={-Stealth,black!75,line width=.65pt},
  box/.style={draw=black!55,fill=white,rounded corners=2pt,line width=.65pt},
  worker/.style={box,fill=black!2},
  muted/.style={font=\sffamily\tiny,text=black!70},
  heading/.style={font=\sffamily\scriptsize\bfseries}]

\node[box,minimum width=2.75cm,minimum height=.63cm,align=center]
  (client) at (4.05,6.87) {\textbf{Client}\\[-1pt]\scriptsize Encrypt query};

\begin{scope}[on background layer]
 \draw[black!35,dashed,rounded corners=4pt,line width=.65pt]
   (.24,1.32) rectangle (7.86,6.32);
\end{scope}
\node[muted,anchor=east] at (7.70,6.14) {One trust domain};

\node[box,minimum width=4.6cm,minimum height=.77cm,align=center]
  (coord) at (4.05,5.57)
  {\textbf{Coordinator (Worker 0)}\\[-1pt] Broadcast query};
\draw[edge] (client.south) -- (coord.north);

\draw[edge] (coord.south) -- (4.05,4.92);
\draw[black!75,line width=.65pt] (2.04,4.92) -- (6.06,4.92);

\node[worker,minimum width=3.03cm,minimum height=1.40cm,align=center]
  (w0) at (2.04,3.95) {};
\node[heading] at (2.04,4.43) {Worker 0};
\node[muted] at (2.04,4.03) {Local DB shard + tables};
\node[font=\sffamily\scriptsize] at (2.04,3.62) {Scan $\rightarrow$ Pack $\rightarrow$ Fold};

\node[worker,minimum width=3.03cm,minimum height=1.40cm,align=center]
  (wlast) at (6.06,3.95) {};
\node[heading] at (6.06,4.43) {Worker $W-1$};
\node[muted] at (6.06,4.03) {Local DB shard + tables};
\node[font=\sffamily\scriptsize] at (6.06,3.62) {Scan $\rightarrow$ Pack $\rightarrow$ Fold};
\node[font=\sffamily\normalsize] at (4.05,4.01) {$\cdots$};

\draw[edge] (2.04,4.92) -- (w0.north);
\draw[edge] (6.06,4.92) -- (wlast.north);

\draw[edge] (w0.south) -- (2.04,2.81);
\draw[edge] (wlast.south) -- (6.06,2.81);
\draw[black!75,line width=.65pt] (2.04,2.81) -- (6.06,2.81);
\node[muted,anchor=east] at (6.2,2.60) {$\approx 28$ KB/worker};

\node[box,minimum width=4.60cm,minimum height=.74cm,align=center]
  (final) at (4.05,1.94)
  {\textbf{Coordinator (Worker 0)}\\[-1pt] Remaining folds + modulus switch};
\draw[edge] (4.05,2.81) -- (final.north);

\node[font=\sffamily\scriptsize,align=center] (out) at (4.05,.75)
  {Encrypted response to client ($\approx$10 KB)};
\draw[edge] (final.south) -- (out.north);
\end{tikzpicture}
}
  \caption{\textbf{Distributed execution of \sys.}
  The coordinator on Worker~0 broadcasts an encrypted query to all workers.
  Each worker executes scan--pack--fold on its shard and returns one ciphertext.
  The coordinator performs the remaining encrypted folds and returns a
  compact response. All workers participate, hiding the target shard.}
  \label{fig:arch}
\end{figure}
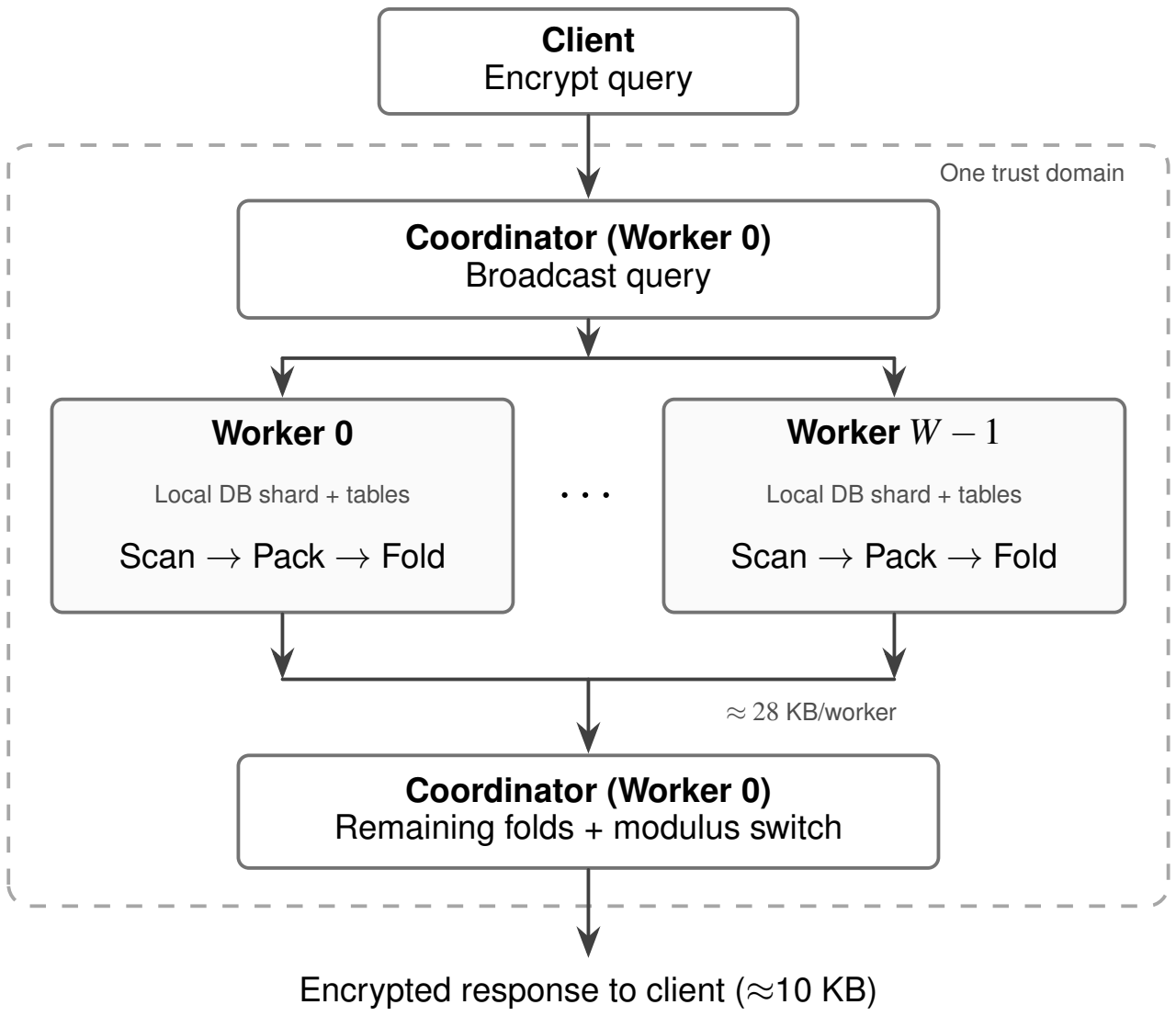

We implement \sys in Rust for Linux CPU servers. Figure~\ref{fig:arch} shows the
architecture of \sys.
The prototype
stores the database matrix $\Dm$ in column-major order, so that each column of $\Dm$ is
contiguous in memory, and implements the
scan--pack--fold protocol described earlier (\sref{sec:protocol}).
It supports both an in-process benchmark and a distributed
implementation that communicates over TCP. We describe the
server-side optimizations and distributed request path below.

\subsection{Database Representation}
The database contains $2^B$ bytes arranged into a matrix
$\Dm \in \Z_p^{\ell_1 \times \ell_2}$ with $\ell_1 = 2^M$ rows and
$\ell_2 = 2^{B-M}$ columns. The scan computes one encrypted 32-bit
result per column of $\Dm$. The server precomputes the
SimplePIR preprocessed database $\Hm = \Am \Dm$ using a public negacyclic matrix, as well
as database-dependent tables for ring packing. The packing
tables use 32-bit entries (approximately 16~KB per column
of $\Dm$), trading server memory for cheaper online work. NTTs accelerate
the setup computations, while the online scan uses native
integer arithmetic. Both the preprocessed database $\Hm$ and the packing tables remain
on the server; clients do not download a hint. Together they take about
24~KB per column, 19\% of the database's size at $\ell_1 = 2^{17}$. Each query uses
a fresh secret key, and the server does not maintain
per-client state.

\subsection{Optimizations}

\paragraph{Vectorized scanning.}
Scanning is the bandwidth-intensive stage of \protocol.
The database is stored as signed bytes, while each encrypted
query element is a 32-bit integer. A straightforward scan
widens database values before multiplication. We instead use
a hand-written AVX-512 VNNI kernel: each query element is
split into four byte planes, and the \texttt{VPDPBUSD}
instruction computes byte-wise dot products over 64 database
bytes at a time. We combine the four partial sums using
shifts and additions modulo $2^{32}$, giving the same result
as the portable integer implementation. To reuse query data
in cache, the kernel processes blocks of 256 rows across
four columns of $\Dm$. Independent groups of columns execute in
parallel using Rayon. Machines without the required AVX-512 features use
the portable scan implementation.

\paragraph{NUMA-aware execution.}
On multi-socket machines, unconstrained thread scheduling
can cause the scan to read remote memory. We divide the
columns of $\Dm$, together with their packing tables,
into contiguous partitions assigned to NUMA nodes. Each node
has its own Rayon thread pool with workers pinned to CPUs on
that node. On Linux, the implementation also requests that
the corresponding memory pages reside on the local node,
including moving pages already placed elsewhere. This
arrangement keeps scanning and packing close to their data
and allows the machine's memory controllers to operate in
parallel.

\subsection{Distributed Query Execution}

For $W$ workers, where $W$ is a power of two, we partition
the columns of $\Dm$ into $W$ contiguous shards.
Worker~0 also acts as coordinator. It distributes the same
encrypted query to every worker and processes its own shard
concurrently. Each worker independently scans and packs its
shard, then performs the initial folding rounds to reduce its
local candidates to one RLWE ciphertext. The coordinator
collects these intermediate ciphertexts (approximately
28~KB per worker) and performs the remaining $\log_2 W$
folding rounds to select the desired shard \emph{under
encryption}. Finally, it modulus-switches the selected
ciphertext and returns an approximately 10~KB response.
Consequently, the client sends the same logical query and
receives the same response format regardless of the number
of workers. All shards participate in the lookup, so the
server does not learn which shard contains the requested
record; no non-collusion assumption is required.

The query's server-side critical path consists of the
slowest worker's scan, packing, and local folding, followed
by collection and coordinator-side folding. While client
communication is independent of $W$ for a fixed database,
query dissemination and the $W$ intermediate responses
consume internal network bandwidth. The distributed prototype
uses fixed partitioning and aborts if a worker fails;
we leave failure recovery for future work. 

\subsection{Key-Value Support}
Index-based PIR retrieves entries by position without revealing the queried
index. However, applications such as TrueCaller or SCT auditing require
key-based lookups. The KV layer lets clients derive a record's position from its key using a small
amount of public metadata. This supports private key-based lookups at the same
cost as index-based retrieval, with 15\% of the table's slots left empty. 

\vheading{KV encoding.} The table is constructed so that each key’s record equals the
byte-wise sum, modulo 256, of $k$ slots determined by hashing the key. This follows
the layout of xor and binary fuse filters~\cite{xorfilters20,binaryfuse22}, with
addition in place of XOR, as ChalametPIR~\cite{chalametpir24} does for keyword PIR,
so that a PIR query can retrieve the sum. A lookup
retrieves the sum of these slots to reconstruct the record. For a missing key,
the returned value is generally meaningless, which the client detects using a
fingerprint stored in the record. 

\vheading{Table layout.} The PIR table is the database matrix $\Dm$ with
$\ell_1 = 2^{17}$ rows. Its columns are organized into buckets of 2,048
consecutive columns, so each bucket is one packed block. Within a bucket, each
row is one 2 KB slot, so a bucket holds $2^{17}$ slots of 2 KB each. Keys are partitioned into
buckets by hashing, and all $k$ slots of a key reside in the same bucket, as in
SparsePIR's partitioning~\cite{dontbedense23}. This
allows the buckets to be constructed independently and in parallel. 

\vheading{Slot selection.} Choosing $k$ slots uniformly at random limits buckets
to low occupancy. We therefore adopt the binary fuse filter layout~\cite{binaryfuse22}, partitioning
each bucket into 128 segments of 1,024 slots. Each key selects a starting
segment and one slot in each of the $k$ consecutive segments that follow. This
allows about 90\% occupancy. We use $k = 5$, which gives the best packing
efficiency in our experiments. 

\vheading{Bucket construction.} Each bucket is constructed offline in plaintext
using peeling~\cite{xorfilters20}, which consists of two phases: 
(1) placement: iteratively assign each key exclusive ownership of a slot referenced
by no other remaining key, establishing a peeling order; and (2)
fill: initialize slots with random bytes and process keys in reverse peeling
order, setting each owned slot to the record minus the sum of its other slots. 
We fill buckets to 85\% occupancy, at which peeling succeeds on the first
attempt, so clients need no per-bucket metadata. 

\vheading{Private lookup.} The client uses public parameters, including the hash seeds,
to determine the bucket and five slots of a key. The
metadata is shared across all clients and only needs to be fetched once.

The KV encoding fits our PIR protocol well. Instead of an encrypted selector
vector containing a single one, the client sets a one at each of the five slots
in the same vector. The server performs the same computation and returns their
byte-wise sum modulo 256. The client decrypts the response to obtain the record
and verifies the fingerprint. Query size, server computation and response size
remain unchanged; the only addition is the client-side hashing. 

\subsection{Discussion}

\vheading{Limitations}. Like other scan-based PIR systems, \sys processes the
entire database for each query, requiring substantial
hardware resources for high query throughput.
\sys supports database updates and query batching,
although we do not evaluate these capabilities.
Our prototype does not support transactional updates,
dynamic repartitioning, or worker failure recovery.
Finally, \sys hides the requested record, but not
client identities or query timing, and assumes
honest-but-curious servers.

\vheading{Use of AI Agents}.
The authors developed the research ideas, designed \sys,
and planned its implementation and evaluation. AI agents
assisted with parts of the implementation; the authors
reviewed the generated code and rigorously tested the system.
AI helped draft initial correctness and security proofs
from our high-level analysis
(\cref{sec:correctness,sec:security-formal}).
The authors substantially revised these drafts for clarity.

\section{Evaluation}
\label{sec:evaluation}

We evaluate whether \sys meets its latency and communication goals at
multi-terabyte scale, where time is spent in \protocol, how it compares
with prior PIR schemes, and the contribution of CPU optimizations. We
then evaluate private Certificate Transparency auditing as an application.

\subsection{Evaluation Setup}

\vheading{Hardware configuration.}
Servers are AWS \texttt{m7a.48xlarge} instances
in \texttt{us-east-1}, each with 192~vCPUs across two AMD EPYC 9R14
sockets (AVX-512), 768~GB DDR5 memory, and a 50~Gbit/s network link.
Distributed experiments use up to 32 instances, with inter-server RTTs
of 0.2--0.5~ms. The client runs on a \texttt{t8i.small} instance with
2~vCPUs and 2~GB memory. All machines run Ubuntu~26.04 (Linux~7.0).

\vheading{Methodology.}
We report the median of at least five queries
after one untimed warm-up; the SCT workload uses 1,000 certificates.
We verify each of \sys's answers against the database, set the CPU governor to
\emph{performance}, and disable automatic NUMA balancing.
All sizes use binary units: 1~KB, 1~MB, 1~GB, and 1~TB denote
$2^{10}$, $2^{20}$, $2^{30}$, and $2^{40}$ bytes.
Although \sys supports database updates and query
batching, our experiments use static databases and
do not batch queries.

\vheading{Baselines.}
We compare \protocol with SimplePIR~\cite{simplepir23} and
ReInsPIRe~\cite{reinspire26}.
ReInsPIRe is the current state of the art in combining high throughput
 with low communication, outperforming similar protocols such
as YPIR~\cite{ypir24}, VIA~\cite{LWZ26}, and InsPIRe~\cite{inspire26}.
We do not compare with protocols making different setup assumptions such as
requiring client-specific setup~\cite{spiral22, CR25, LWZ26}, clients downloading hints~\cite{escape26}, GPUs~\cite{sandwichpir26}, or external
non-colluding servers~\cite{pirex25};
the only exception is SimplePIR, which also requires clients to download
hints.
SimplePIR's server work is equivalent to a plain read of the database, which makes it the lower bound for online time.

\subsection{Scaling to Large Databases}
\label{sec:scale}

\begin{figure}[t]
  \centering
  \includegraphics[width=\columnwidth]{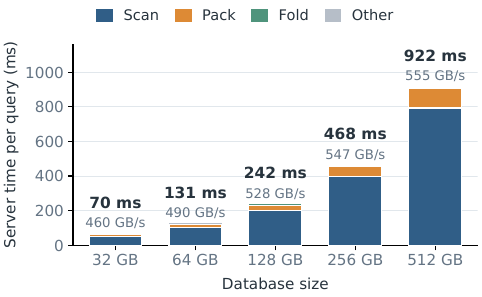}
  \vspace{-20pt}
  \caption{\textbf{Scaling \sys on a single machine.} 
  Each step doubles the database size. Server time grows slightly sub-linearly, as fixed costs
  are amortized and effective throughput (relative to the plaintext database size) rises.
  }
  \label{fig:db-scaling}
\end{figure}

We examine three forms of scaling: growing the database on one machine,
growing the database and cluster together, and adding workers for a
fixed-size database. Throughout, we fix the number of rows at
$\ell_1=2^{17}$ and grow the database by adding columns.

\paragraph{A single server approaches memory bandwidth.}
\Cref{fig:db-scaling} shows that increasing the database from 32 to
512~GB (16\myx) increases server time from 70 to 922~ms, less than
proportionally because fixed per-query costs are amortized. Effective
throughput rises from 460 to 555~GB/s. At 512~GB, scanning alone
sustains 645~GB/s, or 96\% of the machine's measured 672~GB/s memory
bandwidth. Thus, the dominant operation is already close to the
hardware's bandwidth limit; packing and folding add comparatively
little latency.

\begin{figure}[t]
  \centering
  \includegraphics[width=\columnwidth]{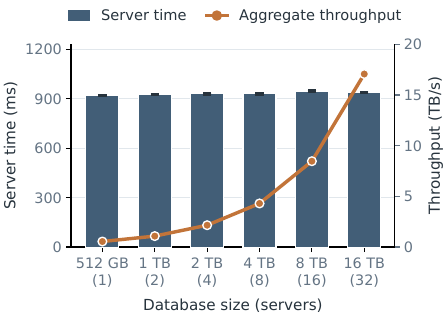}
  \vspace{-20pt}
  \caption{\textbf{Scaling \sys on a distributed cluster.}
  Each step doubles both the database size and the number of servers; each server
  always processes one 512~GB shard. The time to answer a query stays nearly constant,
  rising only 2\% from one server to 32, while aggregate throughput grows linearly.
  }
  \label{fig:dist-scaling}
\end{figure}

\paragraph{Larger clusters preserve per-query latency.}
\Cref{fig:dist-scaling} increases the database and worker count together,
from 512~GB on one worker to 16~TB on 32, keeping each shard at
512~GB. Server time increases by only 2\%, from 919 to 937~ms, while
aggregate throughput rises from 0.54 to 17.1~TB/s. Workers execute
scan--pack--fold independently, returning one 28~KB ciphertext each;
the coordinator completes the encrypted selection and sends a 10~KB
response to the client. At 32 workers, waiting for intermediate results
adds 13.6~ms. The small increase in latency shows that distributed
execution retains the efficiency of the local protocol without making
client communication grow with cluster size.

\begin{figure}[t]
  \centering
  \includegraphics[width=\columnwidth]{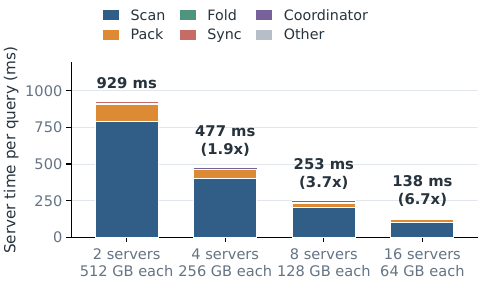}
  \vspace{-20pt}
  \caption{\textbf{Adding servers for a fixed 1~TB database.}
  Each step doubles the number of servers, halving each server's shard. Going from 2 to
  16 servers reduces the time to answer a query by 6.7$\times$, as coordination overhead remains small.
  }
  \label{fig:dist-static-db-scaling}
\end{figure}

\paragraph{More workers reduce latency for a fixed database.}
For a fixed 1~TB database, increasing the number of workers from two
to 16 reduces server time from 929 to 138~ms (6.7\myx speedup with
8\myx more workers; \cref{fig:dist-static-db-scaling}). Smaller shards
reduce the scan and packing work on the critical path. Coordinator-side
folding grows from 0.5 to 2.5~ms but accounts for only 2\% of the
16-worker latency. Thus, encrypted aggregation does not erase the
benefits of distributing the scan.

\vheading{Scaling beyond 16 TB}. Our results suggest that \sys can scale
substantially beyond the 16 TB demonstrated here. Doubling both database size
and worker count keeps the work per worker constant, while adding only one
folding level and approximately 25 KB of client communication. Indeed,
increasing the database size by 32\myx, from 512 GB to 16 TB, increases server
time by just 2\%.
Thus, with sufficient machines, \sys can support much larger
databases without proportionally increasing query latency or
communication. Eventually, network overhead, coordinator
aggregation, and cryptographic noise will constrain further
scaling. However, our current cryptographic parameters already
support databases up to 256 TB under our correctness analysis,
suggesting substantial headroom beyond our evaluated scale. 

\subsection{Query Breakdown}
\label{sec:perf-breakdown}

\begin{table}[t]
  \centering
  \small
  \newcommand{\shadeL}[1]{\multicolumn{1}{@{}>{\columncolor{gray!25}[0pt][\dimexpr\tabcolsep+1pt]\raggedright\arraybackslash}p{1.55cm}}{#1}}
  \newcommand{\shadeM}[1]{\multicolumn{1}{>{\columncolor{gray!25}[\dimexpr\tabcolsep+1pt][\dimexpr\tabcolsep+1pt]}l}{#1}}
  \newcommand{\shadeT}[1]{\multicolumn{1}{>{\columncolor{gray!25}[\dimexpr\tabcolsep+1pt][\dimexpr\tabcolsep+1pt]}r}{#1}}
  \newcommand{\shadeR}[1]{\multicolumn{1}{>{\columncolor{gray!25}[\dimexpr\tabcolsep+1pt][0pt]}r@{}}{#1}}
  \begin{tabularx}{\columnwidth}{@{}>{\raggedright\arraybackslash}p{1.55cm}Xrr@{}}
    \toprule
    \textbf{Stage} & \textbf{Step} & \textbf{Time (ms)} & \\
    \midrule
    \shadeL{\textbf{Setup (one-time)}}
    & \shadeM{\begin{tabular}[t]{@{}l@{}}Worker: preprocessing \\
        Worker: packing tables\end{tabular}}
      & \shadeT{\begin{tabular}[t]{@{}r@{}}59.79 s \\ 21.74 s\end{tabular}}
      & \shadeR{} \\
    \midrule
    \multirow{4}{=}{\textbf{Query generation}}
      & Client: scan query & 7.71 & $\pm$0.11 \\
      & Client: packing keys & 0.79 & $\pm$0.01 \\
      & Client: fold selectors (16) & 5.78 & $\pm$0.06 \\
      & Client: other & 0.22 & $\pm$0.07 \\
    \midrule
    \multicolumn{2}{@{}l}{\emph{\textbf{Query size}}} & \emph{904 KB} & \\
    \midrule
    \multirow{7}{=}{\textbf{Server answer}}
      & Worker: scan & 790.21 & $\pm$1.89 \\
      & Worker: pack & 115.78 & $\pm$0.40 \\
      & Worker: fold (11 levels) & 10.24 & $\pm$1.05 \\
      & Worker: other & 1.57 & $\pm$0.16 \\
      & Coordinator: wait & 13.64 & $\pm$3.79 \\
      & Coordinator: fold (5 levels) & 2.24 & $\pm$0.15 \\
      & Coordinator: other & 1.77 & $\pm$0.10 \\
    \midrule
    \multicolumn{2}{@{}l}{\emph{\textbf{Response size}}} & \emph{10 KB} & \\
    \midrule
    \textbf{Response processing} & Client: decrypt & 0.63 & $\pm$0.01 \\
    \midrule
    \multicolumn{2}{@{}l}{\textbf{Total (per query)}} & \textbf{952.40} & \textbf{$\boldsymbol{\pm}$3.65} \\
    \bottomrule
  \end{tabularx}
    \caption{\textbf{Querying a 16~TB database, end to end.}
    On 32 servers, the memory-bound scan accounts for 83\% of query time. Coordinator wait
    time varies the most but stays low. Times are medians; $\pm$ gives one standard deviation.
  }
  \label{tab:query}
\end{table}

\Cref{tab:query} breaks down an end-to-end query to the 16~TB database.
The full request completes in 952~ms, including client computation;
server-side work dominates. Each worker spends 790~ms scanning and
116~ms packing, versus 10~ms on local folding. The coordinator waits
14~ms for workers and spends only 2.2~ms on its final folds. The
one-time server preprocessing costs are shown separately. These numbers
reinforce the design goal: most query time goes to the memory-bandwidth-
intensive scan, rather than to homomorphic selection or aggregation.

\begin{figure}[t]
  \centering
  \includegraphics[width=\columnwidth]{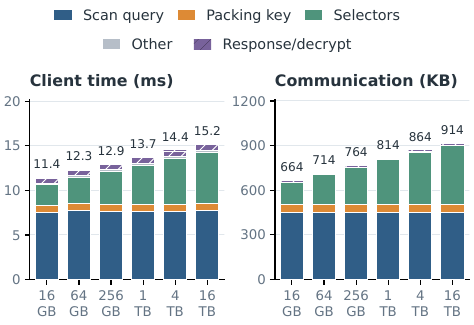}
  \vspace{-20pt}
  \caption{\textbf{Client costs at different database sizes.}
    All costs except fold selectors are constant. Each doubling of the database adds
    one 25~KB selector, so a 1024$\times$ larger database adds only 250~KB and 4~ms;
    responses are always 10~KB.
  }
  \label{fig:client-scaling}
\end{figure}

\Cref{fig:client-scaling} shows that client overhead remains small as
the database grows by 1024\myx, from 16~GB to 16~TB. Query generation
rises from 11.4 to 15.2~ms, while total communication rises from 664 to
914~KB. The scan query, packing keys, and 10~KB response are fixed
in size; each doubling adds one 25~KB folding selector. Consequently,
communication grows logarithmically rather than proportionally with
database capacity.

\subsection{Comparison with State of the Art}
\label{sec:reinspire}

\begin{figure*}[t]
  \centering
  \includegraphics[width=\textwidth]{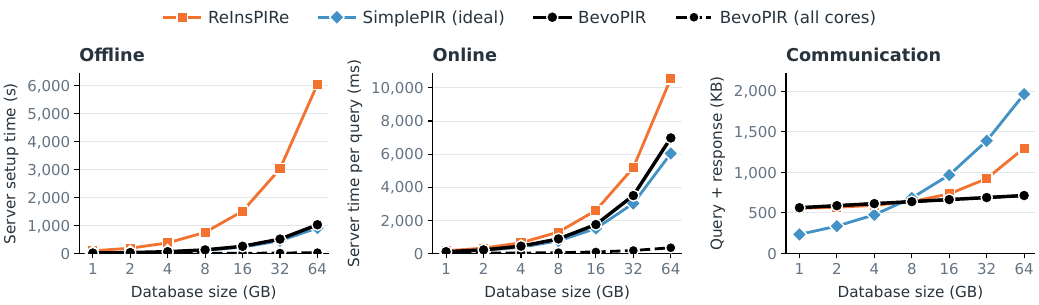}
  \vspace{-20pt}
  \caption{\textbf{Comparison with prior single-server PIR protocols.}
    All protocols run on one thread; \protocol (all cores) uses all 96
    vCPUs. SimplePIR's communication
    excludes the hint each client must download, which grows with the square root of the database size (119~MB at 1~GB to 983~MB at 64~GB).}
  \label{fig:baselines}
\end{figure*}

\Cref{fig:baselines} isolates the protocol-level tradeoff against
SimplePIR~\cite{simplepir23} and ReInsPIRe~\cite{reinspire26} on
1--64~GB databases. We use a single thread on an AWS
\texttt{m7i.24xlarge} and each scheme's published parameters, extending
configurations not reported in the original papers in a manner that
favors that scheme. We use interpolation degree four for ReInsPIRe.
The all-core \protocol result is shown separately for context.

We model SimplePIR's server with the first step of \protocol, so the protocols
can be compared directly.  Its online time and setup time correspond to
\protocol's scan and pre-processing, and its communication follows SimplePIR's
parameters. SimplePIR additionally requires clients to download a
database-dependent hint, which grows with the square-root of the database
size. At 64~GB, the hint is 983~MB; we exclude it from SimplePIR's online
communication measurements. 

ReInsPIRe's setup is 5.9\myx slower at 64~GB, but we attribute most of this to
implementation and expect the two protocols to be much closer, since 82\% of its
setup computes the same hint as ours. Its main extra step, the interpolation
for its Horner evaluation, is a small share of the total.

Each protocol returns a different amount of data per query. SimplePIR returns a
database column, from which the client reads a 1~KB entry, \protocol a 2~KB
record, and ReInsPIRe an entry that grows with the database, from 4~KB at 1~GB
to 256~KB at 64~GB. \protocol can also return larger records by stopping its
fold early. Each skipped fold level doubles the record size; every additional
2~KB of data adds 10~KB to the response.

\paragraph{Low communication without expensive server computation.}
At 64~GB, \protocol takes 7.0~s, compared with 10.6~s for ReInsPIRe
(1.5\myx faster) and 6.0~s for an idealized SimplePIR scan-only
baseline. Thus, packing and folding increase server time by only
16\% over scanning alone. More importantly, \protocol communicates
714~KB per query at 64~GB, compared with 1,298~KB for ReInsPIRe and
1,963~KB for SimplePIR. As database size doubles, \protocol adds only
25~KB of selector communication. This is the benefit of logarithmic-depth folding:
its noise grows slowly enough that the database can grow without enlarging
the scan query or the response, and with little extra computation.

\noindent\textbf{Summary.}
\protocol achieves a better computation--communication tradeoff
than prior hintless, CPU-based PIR protocols, reducing
communication by 45\% and server time by 1.5$\times$ compared
to ReInsPIRe at 64~GB.
More importantly, \sys extends this efficiency to 16~TB,
achieving subsecond queries with under 1~MB of communication.
Our scaling results suggest substantial headroom beyond 16~TB,
as increasing database size and worker count together adds
little latency and only logarithmic communication overhead,
although networking and cryptographic noise eventually impose limits.

\subsection{System Optimizations}
\label{sec:eval-optimizations}

\begin{figure}[t]
  \centering
  \includegraphics[width=\columnwidth]{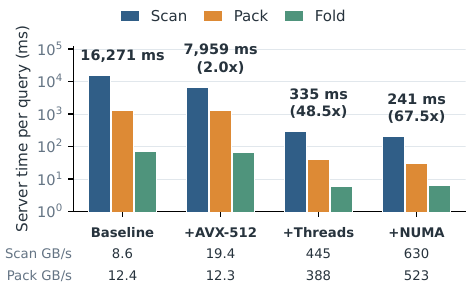}
  \vspace{-20pt}
  \caption{\textbf{Effect of CPU optimizations.}
  On a 128~GB database, each optimization brings the scan closer to the machine's
  memory bandwidth limit; together, they raise scan throughput from 8.6 to 630~GB/s
  (of 672~GB/s available) and reduce server time by 67.5$\times$.
  }
  \label{fig:ablation}
\end{figure}

\Cref{fig:ablation} isolates the CPU optimizations behind \sys's
bandwidth efficiency. On a 128~GB database on one
\texttt{m7a.48xlarge}, applying AVX-512, multithreading, and NUMA-aware
placement cumulatively reduces server time from 16.3~s to 241~ms,
a \textbf{67.5\myx} improvement.

\paragraph{Vectorization.}
On one thread, AVX-512 reduces scan time from 14.9 to 6.6~s
(2.3\myx); overall server time falls from 16.3 to 8.0~s.
AVX-512 mainly helps when there are too few threads to saturate 
memory bandwidth. With enough threads, memory becomes the bottleneck.

\paragraph{Multithreading.}
Using all 192~vCPUs reduces server time to 335~ms (23.7\myx relative
to vectorized single-thread execution). Scanning and packing improve
by 22.9\myx and 31.5\myx, respectively.

\paragraph{NUMA locality.}
On multi-socket machines, pinning workers and their data to the same NUMA node
(\sref{sec:implementation}) further reduces server time to 241~ms
(1.4\myx). Scan throughput rises from 445 to 630~GB/s and packing
throughput from 388 to 523~GB/s. These gains confirm that keeping
memory accesses local is essential to saturating a multi-socket server.

\subsection{Online SCT Auditing}
\label{sec:app}

To demonstrate the utility of \sys for real applications, we build support for
\emph{private SCT auditing}:
checking whether the TLS certificate for a given website is part of a public database of
certificates, without revealing which website we are looking up.

\noindent\textbf{Motivation.}
When a browser visits a website, it checks the website's TLS
certificate to establish a secure connection. Certificate
Transparency (CT) provides an additional safeguard: certificates
are recorded in public logs so that improperly issued certificates
can be detected. Browsers can audit whether a website's certificate
was actually included in a CT log~\cite{rfc9162}, but directly
querying the log reveals which website the user visited.
Chrome currently audits randomly selected certificates using
delayed, $k$-anonymous lookups~\cite{chromiumSCTHandler,chromiumSCTReporter}.
New static CT logs must publish certificates within one
minute~\cite{chromeCTLogPolicy,appleCTLogPolicy}, making fast,
private auditing increasingly useful.
Heimberger et al.~\cite{heimberger25sct} demonstrated private
SCT auditing with CT-specific optimizations on databases up to
512~MB; we evaluate general-purpose key--value PIR on
256~GB databases, 512\myx larger.

\paragraph{Setup.}
Our key-value layer uses 32-byte CT leaf hashes as keys and records,
with five hash slots per key at 85\% occupancy. Each lookup returns a
2~KB block containing 64 records, from which the client checks
membership. Chrome requires SCTs from at least two log
operators~\cite{chromeCTLogPolicy}. We model two independent providers,
Google and Cloudflare, each serving its own 256~GB database across eight
\texttt{m7a.48xlarge} machines (32~GB per worker); the client runs on
a separate \texttt{t8i.small} instance. Based on publicly listed CT
logs~\cite{chromeCTLogList,cloudflareRadarCT}, we estimate 5.83 billion
unexpired entries for Google and 1.87 billion for Cloudflare, requiring
205 and 66~GB, respectively, at 85\% occupancy.
We provision each database with 256~GB, and populate
them with sampled real leaf hashes and uniformly distributed random
hashes, which have the same placement behavior and leave PIR's
full-database scan unchanged. For each SCT, the client routes an encrypted query to the corresponding
provider, hiding the certificate within that provider's database. We
audit 1,000 synthetic certificates, issuing two provider lookups in
parallel per certificate; about 10\% of lookups target absent hashes.

\begin{table}[t]
  \centering
  \small
  \begin{tabularx}{\columnwidth}{@{}Xrr@{}}
    \toprule
    Per certificate                    & p50 & p99 \\
    (two SCT lookups, in parallel)     & \multicolumn{2}{c}{Latency (ms)} \\
    \midrule
    Client: build both queries         & 25.1  & 25.5  \\
    Lookup, provider 1                 & 76.9  & 84.9  \\
    Lookup, provider 2                 & 75.8  & 80.3  \\
    Client: decrypt both               & 1.6   & 1.7   \\
    \midrule
    \textbf{End to end}                & \textbf{103.8} & \textbf{115.6} \\
    \bottomrule
  \end{tabularx}
  \caption{\textbf{Auditing a certificate's two SCTs with \sys.}
    Each log provider serves a 256~GB database on 8 \texttt{m7a.48xlarge} servers; the client, on a
    \texttt{t8i.small} in the same region, sends one lookup to each provider in parallel; a lookup is the
    time from sending a provider its query to receiving its response.
  }
  \label{tab:sct-cert}
\end{table}

\paragraph{Results.}
\Cref{tab:sct-cert} reports a median end-to-end audit latency of
104~ms (p99: 116~ms) for both SCTs, including client computation and
networking. Each provider replies in approximately 76~ms, while
constructing the two queries takes 25~ms; communication is 764~KB
per provider lookup. This demonstrates low-latency private
membership checks using the same \protocol as our other experiments,
without a CT-specific PIR design. The experiment measures hash-based
membership retrieval, not a complete authenticated CT audit; Static CT
also permits indexed retrieval using SCT leaf
indices~\cite{staticCTAPI}.

\section{Conclusion}
\label{sec:conclusion}

We presented \sys, enabling efficient private retrieval
from multi-terabyte databases on commodity CPUs.
By combining a bandwidth-efficient scan, ciphertext packing,
and noise-efficient folding, \protocol balances computation,
communication, and cryptographic noise to achieve low latency
and slowly growing communication costs.
\sys distributes retrieval across CPU servers in one trust
domain, without client-side hints or non-colluding servers.
On a 16~TB database, \sys achieves sub-second query latency
and sub-megabyte communication cost, establishing the
practicality of PIR at multi-terabyte scale under common
deployment constraints.

\section*{Acknowledgments}
We thank Henry Corrigan-Gibbs for many helpful discussions and insights on the protocol
design. David~J.~Wu is supported by NSF CNS-2140975, CNS-2318701, a Sloan Fellowship,
a Microsoft Research Faculty Fellowship, a Google Research Scholar Award, an
Amazon Research Award, and a gift from the Stellar Development Foundation.

\bibliographystyle{plain}
\bibliography{refs}

\appendix
\crefalias{section}{appendix}
\crefalias{subsection}{subappendix}
\crefalias{subsubsection}{subsubappendix}

\section{Cryptographic Description of \protocol}

\label{sec:appendix}
In this section, we provide a formal cryptographic description of \protocol and 
prove that it satisfies our correctness and security requirements. 
We start by introducing some basic cryptographic notation and concepts we need
for the formal analysis.

\paragraph{Preliminaries.} Throughout, we write $\lambda \in \N$ to denote the
security parameter. For a positive integer $m \in \N$, we write
$[m] \deq \{0, 1, \ldots, m - 1\}$, and $\Z_q$ for the integers modulo $q$.
By default, we associate the elements of $\Z_q$ with their representations in
the interval $(-q / 2, q / 2]$.
We say an algorithm is efficient if it runs in probabilistic polynomial time in
the length of its input. We say a function $f = f(\lambda)$ is negligible
if $f(\lambda) = O(\lambda^{-c})$ for all constants $c \in \N$, and we denote this
by writing $f(\lambda) = \negl(\lambda)$. For a finite set $S$, we write
$x \getsr S$ to denote that $x$ is sampled uniformly at random from $S$.

\paragraph{Private information retrieval.}
Next, we recall the notion of private information
retrieval~\cite{chor95pir,kushilevitzOstrovsky97}. Similar to previous
works~\cite{simplepir23,LMRS24,ypir24,inspire26,sandwichpir26,reinspire26}, we allow
for a database-dependent preprocessing step that outputs a collection
of (short) public parameters $\pp$ (used for query generation) and
an encoded database $\edb$ (which the server uses to answer queries).

\begin{definition}[Private Information Retrieval]
\label{def:pir}
  Let $\lambda$ be a security parameter and $N = N(\lambda)$ be the database
  size. A two-message single-server private information retrieval protocol
  with message space $\Zp$ is a tuple of efficient algorithms
  $(\Setup, \Query, \Answer, \Recover)$ with the following syntax:
  \begin{itemize}
    \item $\Setup(1^\lambda, \db) \to (\pp, \edb)$: On input the security
      parameter $\lambda$ and a database $\db \in \Zp^N$, the setup algorithm
      outputs public parameters $\pp$ and an encoded database $\edb$.

    \item $\Query(\pp, i) \to (\ms{st}, \ms{qu})$: On input the public
      parameters $\pp$ and an index $i \in [N]$, the query algorithm outputs the
      client state $\ms{st}$ and a query $\ms{qu}$.
    
    \item $\Answer(\edb, \ms{qu}) \to \ms{ans}$: On input the encoded database
      $\edb$ and a query $\ms{qu}$, the answer algorithm outputs an answer
      $\ms{ans}$.

    \item $\Recover(\ms{st}, \ms{ans}) \to d$: On input the client state
      $\ms{st}$ and an answer $\ms{ans}$, the recovery algorithm outputs a
      value $d \in \Zp$.
  \end{itemize}
  We require the protocol to satisfy the following properties:
  \begin{itemize}
    \item \textbf{Correctness:} The protocol has correctness error
      $\delta = \delta(\lambda)$ if for all $\lambda \in \N$, all databases
      $\db \in \Zp^N$, and all indices $i \in [N]$, and taking
      $(\pp, \edb) \gets \Setup(1^\lambda, \db)$,
      $(\ms{st}, \ms{qu}) \gets \Query(\pp, i)$, and 
      $\ms{ans} \gets \Answer(\edb, \ms{qu})$, we have that
      \[ \Pr\left[\Recover(\ms{st}, \ms{ans}) = \db_i \right] \ge 1 - \delta. \]
      Here, $\db_i \in \Zp$ denotes the $\ord{i}$ record in $\db$.

    \item \textbf{Efficiency:} The size of the public parameters, the query, and the
      response are all sublinear in the size of the database. Specifically, for all databases
      $\db \in \Zp^N$ and all indices $i \in [N]$, the size of the public parameters
      $\pp$ output by $\Setup(1^\lambda, \db)$, the size of the query $\ms{qu}$ output by
      $\Query(\pp, i)$, and the size of the answer $\ms{ans}$ output by $\Answer(\edb, \ms{qu})$
      are all $o(N \log p)$.

    \item \textbf{Query privacy:} For a bit $\beta \in \zo$ and an adversary
      $\mathcal{A}$, define the query privacy experiment $\mathsf{Expt}_\beta$
      as follows:
      \begin{itemize}
        \item On input $1^\lambda$, the adversary outputs a database
          $\db \in \Zp^N$.

        \item The challenger computes
          $(\pp, \edb) \gets \Setup(1^\lambda, \db)$ and gives $(\pp, \edb)$ to
          $\mathcal{A}$.

        \item The adversary outputs a pair of indices
          $i_0, i_1 \in [N]$. The challenger computes
          $(\ms{st}, \ms{qu}) \gets \Query(\pp, i_\beta)$ and gives
          $\ms{qu}$ to $\mathcal{A}$.

        \item The adversary outputs a bit $\beta' \in \zo$, which is the
          output of the experiment.
      \end{itemize}
      The protocol satisfies query privacy if for all efficient adversaries
      $\mathcal{A}$, there exists a negligible function $\negl(\cdot)$ such that for all
      $\lambda \in \N$,
      \[ \bigl|\Pr[\mathsf{Expt}_0 = 1] - \Pr[\mathsf{Expt}_1 = 1]\bigr| = \negl(\lambda). \]
  \end{itemize}
\end{definition}

\subsection{Protocol Construction}
\label{sec:construction}

We now give the formal description of \protocol. Like several
prior works~\cite{ypir24,inspire26,sandwichpir26,reinspire26}, \protocol
starts from SimplePIR~\cite{simplepir23} and compresses the SimplePIR response
with LWE-to-RLWE ring packing. In this work, we use the ring packing algorithm from
ReinsPIRe~\cite{reinspire26}, which works over a native power-of-two modulus. After packing,
\protocol selects one of the packed RLWE encodings (containing the record of interest) using
a homomorphic CMUX operation (following \cite{gentryHalevi2019,MCR21,spiral22}). Specifically,
this step relies on the external product between RLWE encodings and
GSW encodings~\cite{CGGI18,CGGI20}. This folding step ensures that the final server's
response consists of just a single RLWE encoding.
We now recall some basic lattice preliminaries and a formal description of the
building blocks we use. Finally, we give the formal protocol in \cref{fig:construction}.

\vheading{Lattice-based cryptography notation.} 
We use bold lowercase letters (e.g., $\uv$, $\vv$) for vectors and bold uppercase
letters (e.g., $\Am$, $\Bm$) for matrices. All vectors are column vectors. We
write $\Am^\TT$ for the transpose of $\Am$, and similarly, we write $\uv^\TT$ to denote
a row vector. For $i \in [m]$, we write $\uv_i \in \{0,1\}^m$ for
the indicator vector that is $1$ at index~$i$ and $0$ elsewhere. Throughout,
$n$ is a power of two, and we define $R = \Z[x]/(x^n + 1)$ to be the cyclotomic ring of degree $n$.
We write $R_q = R / qR = \Z_q[x]/(x^n+1)$.
We identify a polynomial $f = \sum_{i \in [n]} f_i x^i \in R$ with its
coefficient vector $\fv = (f_0, \ldots, f_{n-1})^\TT \in \Z^n$. Similarly, we identify
a vector in $R^m$ with the vector in $\Z^{mn}$ obtained by concatenating the coefficient
vectors of its components. We write
$\|\cdot\|$ for the $\ell_\infty$ norm of a vector, of a matrix (the largest
absolute value of its entries), and of the coefficient vector of a polynomial. For $x \in \R$, we write $\round{x}$ to denote the nearest
integer to $x$. For moduli $q, q'$, the map $\round{\cdot}_{q,q'} \colon \Z_q \to \Z_{q'}$
lifts its input to the representative $x \in (-q/2, q/2]$ and outputs
$\round{(q'/q) \cdot x} \bmod q'$. We extend it coefficient-wise to
polynomials and component-wise to vectors.

\vheading{Gaussians and subgaussians.} For $\sigma > 0$, we write $D_{\Z,\sigma}$ for the
discrete Gaussian distribution over $\Z$ where $\Pr[x] \propto \exp(-\pi x^2 / \sigma^2)$. We write
$D_{R,\sigma}$ to denote the distribution that samples each coefficient of the polynomial (over $R$) independently from
$D_{\Z,\sigma}$. A random variable $X$ is subgaussian with parameter $\sigma$
if $\Pr[|X| > t] \le 2\exp(-\pi t^2/\sigma^2)$ for all $t \ge 0$. We call
$\sigma^2$ its variance. The discrete Gaussian distribution $D_{\Z,\sigma}$ is subgaussian with parameter $\sigma$.
A $B$-bounded random variable (i.e., a random variable $X$ where $\Pr[|X| \le B] = 1$) with mean $0$ is 
subgaussian with parameter $\sqrt{2\pi} B$.
If $X$ is $\sigma$-subgaussian, then $cX$ is $|c|\sigma$-subgaussian, and a sum
of independent $\sigma_i$-subgaussian variables is subgaussian with variance
$\sum_i \sigma_i^2$. If the coefficients of $f \in R$ are independent and $\sigma$-subgaussian,
and the coefficients of $g \in R$ are $B$-bounded, then each
coefficient of $fg$ is subgaussian with variance $n B^2 \sigma^2$~\cite[Lemma 2.6]{spiral22}.
Like previous lattice-based PIR schemes~\cite{ACLS18,gentryHalevi2019,MCR21,spiral22,LMRS24,ypir24,respire24,reinspire26},
we use the \emph{independence heuristic} in our noise analysis. Under the independence heuristic,
we model the error terms that arise during homomorphic operations (including
rounding errors), as independent zero-mean
subgaussian variables, and bound the variance of the result rather than its
worst-case magnitude. The heuristic only affects correctness, not security.

\vheading{The ring LWE assumption.} Security of our scheme relies on a circular variant
of the ring learning with errors (RLWE) assumption~\cite{regev09,LPR10}. The assumption is parameterized by lattice
parameters $n, m, q, \sigma$, where $n$ is a power of two. We consider the normal form variant
of the assumption where the secret is also sampled from the error distribution; this is equivalent
to the standard variant~\cite{ACPS09}. Formally, the normal-form RLWE assumption $\ms{RLWE}_{n, m, q, \sigma}$
asserts that the following two distributions are computationally indistinguishable:
\[ (\av , s \av + \ev) \ \text{and} \ 
   (\av, \vv), \]
where $\av \getsr R_q^m$, $s \gets D_{R, \sigma}$, $\ev \gets D_{R, \sigma}^m$, and $\vv \getsr R_q^m$.
The circular variant we use says that the above holds even given encodings that depend on the secret $s$.
Circular-security assumptions are commonly used when building lattice-based homomorphic
encryption~\cite{Gen09,BV11,BGV12,Bra12} and RLWE-based PIR
schemes~\cite{ACLS18,AYAAG21,MCR21,spiral22,LMRS24,ypir24,respire24,inspire26,LWZ26,sandwichpir26,reinspire26}.
The variant we use says that RLWE holds even given the packing key of our ring
packing procedure, which consists of such encodings. We state it formally in
\cref{def:pack-security}.

\vheading{LWE and RLWE encodings.} Next, we recall the structure of an LWE encoding and 
a ring LWE encoding. We will also refer to encodings as ciphertexts.

\begin{definition}[LWE Encoding]
\label{def:lwe-ct}
Let $n, q \in \N$ and let $\sv \in \Z^n$ be a secret key. A pair
$(\Am, \bv^\TT) \in \Z_q^{n \times \ell} \times \Z_q^\ell$ is an \emph{LWE encoding} of
$\muv^\TT \in \Z_q^\ell$ under $\sv$ with error $\ev^\TT \in \Z^\ell$ if
\[ \bv^\TT - \sv^\TT \Am = \muv^\TT + \ev^\TT \pmod{q}. \]
We refer to $\Am$ as the \emph{mask} and $\bv^\TT$ as the \emph{body} of the encoding.
We will also refer to $(\Am, \bv^\TT)$ as $\ell$ scalar LWE encodings (i.e., for each $i \in [\ell]$,
$(\av_i, b_i)$ is an encoding of the 
\emph{scalar} $\mu_i \in \Zq$, where $\av_i \in \Zq^n$ denotes the $\ord{i}$ column of $\Am$,
$b_i \in \Zq$ is the $\ord{i}$ component of $\bv$, and $\mu_i \in \Zq$ is the $\ord{i}$
component of $\muv$).
\end{definition}

\begin{definition}[RLWE Encoding]
\label{def:rlwe-ct}
Let $n$ be a power of two, $q \in \N$, and $s \in R$ be a secret key.
A pair $(a, b) \in R_q^2$ is an \emph{RLWE encoding} of $\mu \in R_q$ under $s$
with error $e \in R$ if
\[ b - s a = \mu + e \pmod{q}. \]
\end{definition}

\begin{lemma}[Decoding]
\label{lem:decode}
Let $p < q$ and $\Delta = \lfloor q/p \rfloor$. Suppose
$v = \Delta m + e \pmod q$ where $m \in \Z_p$ and
$|e| < q/(2p) - (q \bmod p)$. Then $\round{v}_{q,p} = m$. 
The same holds over $R_q$ when $\norm{e} < q / (2p) - (q \bmod p)$.
\end{lemma}

\vheading{Approximate gadget decomposition.} \protocol uses a \emph{truncated}
(or \emph{approximate}) gadget decomposition, a standard technique in
lattice-based cryptography~\cite{MP12,CGGI16,CGM19,CGGI20} that trades additional
noise for a smaller number of digits (and hence shorter encodings). The
truncated decomposition first rounds off the low-order bits of each input
coefficient and then outputs the base-$z$ decomposition of the remaining high-order bits.
Formally, let $z \in \N$ be the decomposition base
and $t \in \N$ be the decomposition length
where $z^t$ divides $q$. We define the approximate gadget vector to be
$\gv_{z, t}^\TT = (q/z^t) \cdot [1, z, \ldots, z^{t-1}] \in \Z^t$.
We write $\gv_{z, t}^{-1} \colon R_q \to R^t$ to denote the gadget decomposition operator.
For each coefficient $c \in \Zq$ of the input polynomial, it computes
$c' = \round{z^t c / q} \in [-z^t/2, z^t/2]$ and outputs the
base-$z$ representation of $c'$ with $t$ digits where each digit is in the range
$(-z/2, z/2]$. Thus, for all $r \in R_q$, we have $\norm{\gv^{-1}(r)} \le z/2$ and
\[ \gv^\TT \cdot \gv^{-1}(r) = r + \varepsilon \pmod q, \]
where $\varepsilon \in R$ and $\norm{\varepsilon} \le q/(2z^t)$.
When $z^t = q$, we have $\varepsilon = 0$, and we recover the standard gadget
decomposition~\cite{MP12}.
For a dimension $n \in \N$, we write
$\Gm_{n, z, t} = \Im_n \otimes \gv_{z, t}^\TT \in \Z^{n \times nt}$
to denote the gadget matrix and
$\Gm_{n, z, t}^{-1} \colon R_q^n \to R^{nt}$ to denote the map that applies
$\gv_{z,t}^{-1}$ component-wise. Note that we can define the decomposition operator
$\gv^{-1}_{z, t}$ in exactly the same way even when $z^t$ does not divide $q$.
However, in these cases, the gadget vector $\gv_{z, t}$ is no longer an integer vector.
Finally, when the gadget decomposition parameters $z, t$ and dimension $n$ are clear from context, we drop them
from the subscript for ease of exposition.

\vheading{Ring packing.} We use the ring packing procedure from
ReinsPIRe~\cite{reinspire26}. It is a variant of the InsPIRe
packing procedure~\cite{inspire26} adapted to the setting of a power-of-two modulus $q$.
Concretely, the ring packing procedure takes
$n$ LWE encodings, and outputs an RLWE
encoding whose coefficients correspond to the 
encoded values associated with the LWE encodings.
Formally, we can model the ring packing algorithm as consisting of two algorithms,
which are parameterized by lattice parameters $n, q \in \N$, a gadget decomposition base $z \in \N$,
and a gadget decomposition length $t \in \N$:
\begin{itemize}
\item $\mathsf{KeyGen}(s, \av_\pk, \sigma) \to \bv_\pk$: On input a secret
  $s \in R$, a mask $\av_\pk \in R_q^{2t}$, and an error width parameter $\sigma$, the
  key-generation algorithm outputs
  a packing key $\bv_\pk \in R_q^{2t}$.

\item $\mathsf{Pack}((\av_\pk, \bv_\pk), (\Am, \bv^\TT)) \to (a^*, b^*)$: On
  input the mask $\av_\pk$, the packing key $\bv_\pk$, and
  $n$ scalar LWE encodings $(\Am, \bv^\TT)$ where $\Am \in \Zq^{n \times n}$ and $\bv \in \Zq^n$,
  the packing algorithm outputs an RLWE encoding $(a^*, b^*) \in R_q^2$.
\end{itemize}

\begin{theorem}[{ReinsPIRe Packing~\cite[adapted]{reinspire26}}]
\label{thm:packing}
Let $n, q$ be powers of two and $R = \Z[x]/(x^n+1)$. Let
$z \in \N$ be the decomposition base and $t \in \N$ be the decomposition length,
where $z^t$ divides $q$. Let $s \in R$ be a secret key and let
$\sv \in \Z^n$ be its coefficient vector. Suppose the entries of $\sv$ are independent and
subgaussian with parameter $\sigma_s$. Let $\sigma_\pk > 0$ be an error width parameter
for the packing key. Take any $\av_\pk \in R_q^{2t}$ and let
$\bv_\pk \leftarrow \mathsf{KeyGen}(s, \av_\pk, \sigma_\pk)$.
Let $(\Am, \bv^\TT) \in \Z_q^{n \times n} \times \Z_q^n$ be an
LWE encoding of $\muv^\TT \in \Z_q^n$ under $\sv$ with error $\ev^\TT \in \Z^n$,
and suppose every entry of $\Am$ is a multiple of $n$. Let
$(a^*, b^*) = \mathsf{Pack}((\av_\pk, \bv_\pk), (\Am, \bv^\TT))$.
Then, the following holds:
\begin{itemize}
\item \textbf{Correctness:} $(a^*, b^*)$ is an RLWE encoding of
  $\sum_{k \in [n]} \mu_k x^k$ under $s$ with error
  $\sum_{k \in [n]} e_k x^k + e_{\mathsf{pack}}$. Under the independence
  heuristic, the coefficients of $e_{\mathsf{pack}} \in R$ are subgaussian with
  variance\footnote{Our bound differs from that in~\cite[Lemma 4]{reinspire26} in two respects.
  First, the bound from \cite{reinspire26} has an
  additional error term $e_{\mathsf{div}}$, which comes from a rounding step where ReinsPIRe
  divides the columns of $\Am$ by $n$~\cite[Appendix D.1, Lemma 10]{reinspire26}. In the setting where
  the entries of $\Am$ are all multiples of $n$, this division is exact and
  $e_{\mathsf{div}} = 0$. This has the additional benefit of being able to avoid having 
  to sample the secret key from a ternary distribution,
  which ReinsPIRe does in order to reduce the noise from $e_{\mathsf{div}}$. Second, our bound includes
  the additional $(q/z^t)^2\sigma_s^2$ error term due to the use of a truncated
  gadget decomposition. The ReinsPIRe protocol uses the truncated gadget decomposition in its
  implementation~\cite[Appendix E.1]{reinspire26}, but the corresponding error
  term does not appear in~\cite[Lemma 4]{reinspire26} (which considers an exact gadget decomposition).}
  \[ \sigma_{\mathsf{pack}}^2 \le \frac{n^2}{4}\left( t z^2 \sigma_\pk^2 + \bigl(\tfrac{q}{z^t}\bigr)^2\sigma_s^2 \right). \]

  \item \textbf{Packing structure:} The mask $a^* \in R_q$ depends only on $\Am$ and
  $\av_\pk$. Moreover, there is a matrix $\Tm \in \Z^{n \times 2tn}$ that only
  depends on $\Am$ and $\av_\pk$ where $\norm{\Tm} \le nz / 2$ such that
  \[ \bv^* = \bv + \Tm \cdot \bv_\pk \in \Z_q^n, \]
  where $\bv^* \in \Z_q^n$ is the coefficient vector of $b^*$, and we identify
  $\bv_\pk$ with its coefficient vector in $\Z_q^{2tn}$.
\end{itemize}
\end{theorem}

\vheading{Ring GSW encodings.} Similar to \cite{gentryHalevi2019,MCR21,spiral22},
the folding step in our protocol consists of a sequence of homomorphic selections.
In a homomorphic selection operation, we have two RLWE encodings of $\mu_0, \mu_1 \in R_q$
and an encoding of a bit $\beta \in \zo$. The output is an RLWE encoding of $\mu_\beta \in R_q$.
This operation is commonly 
referred to as a controlled multiplexer (CMUX) operation~\cite{CGGI18,CGGI20}. To implement
this operation, we rely on the external
product~\cite{CGGI18,CGGI20} between an RLWE encoding and a bit encoding
under the Gentry-Sahai-Waters (GSW)~\cite{gsw13} scheme. We start with the definition
of a ring GSW encoding:

\begin{definition}[Ring GSW Encodings]
\label{def:gsw}
Let $n, q$ be lattice parameters, $z$ be the decomposition base, and $t$ be the decomposition
length where $z^t$ divides $q$. Let $\gv = \gv_{z, t} \in \Z^t$ be the
associated (truncated) gadget vector and let $\Gm = \Im_2 \otimes \gv^\TT \in \Z^{2 \times 2t}$. Let
$s \in R$ and $\bar{\sv}^\TT = [-s \mid 1] \in R^2$. A matrix
$\Cm \in R_q^{2 \times 2t}$ is a \emph{ring GSW encoding} of a bit $\beta \in \{0,1\}$ under
$s$ with error $\ev \in R^{2t}$ if
\[ \bar{\sv}^\TT \Cm = \beta \cdot \bar{\sv}^\TT \Gm + \ev^\TT \pmod{q}. \]
Note that $\bar{\sv}^\TT \Gm = [\, -s\gv^\TT \mid \gv^\TT \,]$.
\end{definition}

Given a GSW encoding $\Cm \in R_q^{2 \times 2t}$ and an RLWE encoding
$\cv \in R_q^2$, their external product~\cite{CGGI18,CGGI20} is
$\Cm \cdot \Gm^{-1}(\cv) \in R_q^2$. Observe that if $\Cm$ encodes a bit $\beta \in \zo$
and $\cv$ encodes a value $\mu \in R_q$ with error $e \in R$ under the same secret
key $s \in R$ (so that $\bar{\sv}^\TT \cv = \mu + e \pmod q$), then
\[ \begin{aligned}
\bar{\sv}^\TT \Cm \cdot \Gm^{-1}(\cv)
  &= \bigl(\beta \cdot \bar{\sv}^\TT \Gm + \ev^\TT\bigr) \cdot \Gm^{-1}(\cv) \\
  &= \beta \cdot \bar{\sv}^\TT (\cv + \boldsymbol{\varepsilon}) + \ev^\TT \Gm^{-1}(\cv) \\
  &= \beta\mu + \beta e + \beta \cdot \bar{\sv}^\TT \boldsymbol{\varepsilon}
     + \ev^\TT \Gm^{-1}(\cv) \pmod q,
\end{aligned} \]
where $\boldsymbol{\varepsilon} = \Gm \cdot \Gm^{-1}(\cv) - \cv \in R^2$ is the
decomposition error, with $\norm{\boldsymbol{\varepsilon}} \le q/(2z^t)$. Thus,
$\Cm \cdot \Gm^{-1}(\cv)$ is an RLWE encoding of $\beta\mu$ under $s$ with error
$\beta (e + \bar{\sv}^\TT \boldsymbol{\varepsilon}) + \ev^\TT \Gm^{-1}(\cv)$.
To implement homomorphic selection that uses an encoded bit $\beta \in \zo$ to select
between one of two RLWE encodings, we simply homomorphically
evaluate the following function
\[ \ms{CMUX}(\beta, \mu_0, \mu_1) \deq \mu_0 + \beta (\mu_1 - \mu_0). \]
Thus, we define the homomorphic selection operation $\Select$ as follows:
\[ \Select(\Cm, \cv_0, \cv_1) := \cv_0 + \Cm \cdot \Gm^{-1}(\cv_1 - \cv_0). \]

\vheading{Modulus switching.} Finally, we use standard modulus switching~\cite{BV11,BGV12}
to reduce the response size. Here, we state the version from \cite{spiral22} where
we scale the mask and the body component of the RLWE encoding separately.

\begin{lemma}[Modulus Switching~{\cite[Theorem~3.4, adapted]{spiral22}}]
\label{lem:modswitch}
Let $n$ be a power of two and let $R = \Z[x] / (x^n + 1)$.
Let $q > q_1 \ge q_2 > p$ with $q_2 \mid q_1$, and let $(a, b) \in R_q^2$ with
$b - sa = \lfloor q/p \rfloor \mu + e \pmod{q}$ for some $s, e, \mu \in R$
where $\|\mu\| \le p/2$. Suppose the coefficients of $s$ are
independent and subgaussian with parameter $\sigma_s$. Let
$a' = \round{a}_{q,q_1} \in R_{q_1}$ and $b' = \round{b}_{q,q_2} \in R_{q_2}$. Then
\[ (q_1/q_2) \cdot b' - sa' = \lfloor q_1/p \rfloor \mu + (q_1/q) \cdot e + e_1 + e_2 \pmod{q_1}, \]
where $e_1, e_2 \in \mathbb{Q}[x]/(x^n + 1)$,
\[ \|e_1\| \le \frac{1}{2}\left(\frac{q_1}{q_2} + (q_1 \bmod p) + \frac{q_1}{q}(q \bmod p)\right), \]
and, under the independence heuristic, the coefficients of $e_2$ are subgaussian with variance
$n\sigma_s^2/4$.
\end{lemma}

\vheading{The \protocol protocol.} We provide the formal description of 
\protocol in \Cref{fig:construction} and our specific parameter instantiations 
in \cref{tbl:params}.

\begin{figure*}[!t]
\centering
\framebox{\begin{minipage}{0.97\textwidth}
\small
\textbf{Parameters.} Let $n$ be a power of two and $R = \Z[x]/(x^n+1)$. Let $p$
be the plaintext modulus. Let $\qqry \le \qscan \le \qpack$ and $\qgsw \le \qpack$ be powers of two
where $n\qscan \le \qpack$. Let $\qfold < \qpack$ be an NTT-friendly modulus
(i.e., $\qfold \equiv 1 \pmod{2n}$). Let $p < \qrespb \le \qresp < \qfold$ be
powers of two. Let $\Delta = \qscan/p$. Let $\sigma$ be the error width. Let
$(\mathsf{KeyGen}, \mathsf{Pack})$ be
the ring-packing algorithms from \cref{thm:packing} with modulus $q = \qpack$, gadget
decomposition base $z_\pk$, and decomposition length
$t_\pk$, where $z_\pk^{t_\pk}$ divides $\qpack$. Let
$z_\gsw, t_\gsw$ be the GSW gadget decomposition
base and decomposition length, respectively, where $z_\gsw^{t_\gsw}$ divides
$\qpack$. Let $\gv_\gsw = \gv_{z_\gsw, t_\gsw} \in \Z^{t_\gsw}$ be the
gadget vector (with respect to modulus $\qpack$), and let
$\Gm_\gsw^{-1} \colon R_{\qfold}^2 \to R^{2t_\gsw}$ be the
gadget decomposition operator (with respect to modulus $\qfold$).

\medskip
\textbf{Algorithms:}
\begin{compactitem}
\item $\Setup(1^\lambda, \Dm)$: On input the security parameter $\lambda$
and the database $\Dm \in \Zp^{\ell_1 \times \ell_2}$ where
$\ell_1 = m n$ and $\ell_2 = 2^\nu n$ for some $m, \nu \in \N$, the setup algorithm
proceeds as follows:
  \begin{compactenum}
  \item \textbf{Scan parameters.} Sample $\tilde{\av} \getsr R_{\qpack}^m$ and let
    $\av = \tilde{\av} \bmod \qscan \in R_{\qscan}^m$. Let
    $\Am \in \Z_{\qscan}^{n \times \ell_1}$ be the nega-cyclic matrix associated with $\av$.
    Compute the SimplePIR preprocessed matrix $\Hm = \Am\Dm \in \Z_{\qscan}^{n \times \ell_2}$ and parse
    $\Hm = [\Hm_0 \mid \cdots \mid \Hm_{2^\nu-1}]$ where $\Hm_k \in \Z_{\qscan}^{n \times n}$.
    
    \item \textbf{Packing parameters.} Sample $\av_\pk \getsr R_{\qpack}^{2t_\pk}$.
    For each $k \in [2^\nu]$, compute the output mask $a^*_k \in R_{\qpack}$ and the
    matrix $\Tm_k \in \Z^{n \times 2t_\pk n}$ from \cref{thm:packing} 
    where $(\qpack/\qscan) \cdot \Hm_k$ is the (lifted) mask associated with the input
    LWE encodings and $\av_\pk$ is the mask associated with the packing key.
    Set $\bar{a}_k = \round{a^*_k}_{\qpack,\qfold} \in R_{\qfold}$.

    \item \textbf{Folding parameters.} For each $r \in [\nu]$,
    sample $\tilde{\av}_{\gsw,r} \getsr R_{\qpack}^{2t_\gsw}$. 
    Let $\av_{\gsw,r} = \round{\tilde{\av}_{\gsw,r}}_{\qpack,\qfold} \in R_{\qfold}^{2t_\gsw}$.
  
  \item \textbf{Output.} Output $\pp = (\av, \av_\pk, (\tilde{\av}_{\gsw,r})_{r \in [\nu]})$
    and $\edb = (\Dm, (\bar{a}_k, \Tm_k)_{k \in [2^\nu]}, (\av_{\gsw,r})_{r \in [\nu]})$.
  \end{compactenum}
\item $\Query(\pp, (i_1, i_2))$: 
  On input the public parameters 
  $\pp = (\av, \av_\pk, (\tilde{\av}_{\gsw,r})_{r \in [\nu]})$ and an index
  $(i_1, i_2) \in [\ell_1] \times [\ell_2]$, let
  $k = \floor{i_2/n} \in [2^\nu]$ and write $k = \sum_{r \in [\nu]} k_r 2^r$ where
  $k_r \in \{0,1\}$. Then, the query algorithm proceeds as follows:
  \begin{compactenum}
  \item Sample $s \leftarrow D_{R,\sigma}$. Let $\sv \in \Z^n$ be its coefficient
    vector and $\bar{\sv} = (-s, 1)^\TT \in R^2$.

  \item Sample $\ev \leftarrow D_{R,\sigma}^m$, compute
    $\tilde{\qv} = s\av + \ev + \Delta \cdot \uv_{i_1} \in R_{\qscan}^m$,
    and set $\qv = \round{\tilde{\qv}}_{\qscan,\qqry} \in R_{\qqry}^m$,
    where $\uv_{i_1} \in R^m$ is the vector of
    polynomials whose coefficient vector is the $\ord{i_1}$ indicator vector.

  \item Compute the packing key $\bv_\pk \leftarrow \mathsf{KeyGen}(s, \av_\pk, \sigma) \in R_{\qpack}^{2t_\pk}$.

  \item For $r \in [\nu]$, sample
    $\ev_{\gsw,r} \leftarrow D_{R,\sigma}^{2t_\gsw}$ and compute
    $\tilde{\bv}^\TT_{\gsw,r} = s\,\tilde{\av}^\TT_{\gsw,r} + \ev_{\gsw,r}^\TT + k_r \cdot [\, -s\gv_\gsw^\TT \mid \gv_\gsw^\TT \,] \in R_{\qpack}^{2t_\gsw}$.
    Let $\bv_{\gsw,r} = \round{\tilde{\bv}_{\gsw,r}}_{\qpack,\qgsw} \in R_{\qgsw}^{2t_\gsw}$.
  \item Output $\mathsf{st} = (s, i_2)$ and
    $\mathsf{qu} = (\qv, \bv_\pk, (\bv_{\gsw,r})_{r \in [\nu]})$.
  \end{compactenum}
\item $\Answer(\edb, \mathsf{qu})$:
  On input the encoded database
  $\edb = (\Dm, (\bar{a}_k, \Tm_k)_{k \in [2^\nu]}, (\av_{\gsw,r})_{r \in [\nu]})$ and the query
  $\mathsf{qu} = (\qv, \bv_\pk, (\bv_{\gsw,r})_{r \in [\nu]})$, the answer algorithm
  proceeds as follows:
  \begin{compactenum}
  \item \textbf{Scan.} Identify $\qv$ with its coefficient vector in
    $\Z_{\qqry}^{\ell_1}$ and compute
    $\rv^\TT = (\qscan/\qqry) \cdot \qv^\TT \Dm \in \Z_{\qscan}^{\ell_2}$
    and parse $\rv^\TT = [\rv_0^\TT \mid \cdots \mid \rv_{2^\nu-1}^\TT]$
    with $\rv_k \in \Z_{\qscan}^n$.
  
  \item \textbf{Pack.} For each $k \in [2^\nu]$, compute
    $\bv^*_k = (\qpack/\qscan) \cdot \rv_k + \Tm_k \cdot \bv_\pk \in \Z_{\qpack}^n$.
    Let $b^*_k \in R_{\qpack}$ be the polynomial with coefficient vector
    $\bv^*_k$, and set
    $\cv^{(0)}_k = \big( \bar{a}_k, \round{b^*_k}_{\qpack,\qfold} \big) \in R_{\qfold}^2$.

  \item \textbf{Fold.} For $r = 0, \ldots, \nu - 1$, let
    $\Cm_r = [\av_{\gsw,r} \mid \round{\bv_{\gsw,r}}_{\qgsw,\qfold}]^\TT \in R_{\qfold}^{2 \times 2t_\gsw}$
    and, for each $j \in [2^{\nu - r - 1}]$, compute
    $\cv^{(r+1)}_j = \Select\big( \Cm_r, \cv^{(r)}_{2j}, \cv^{(r)}_{2j+1} \big)$.
  
  \item \textbf{Modulus switch.} Write $\cv^{(\nu)}_0 = (a^{(\nu)}, b^{(\nu)})$ and
    output $\mathsf{ans} = \bigl(\lfloor {a^{(\nu)}} \rceil_{\qfold,\qresp},
      \lfloor {b^{(\nu)}} \rceil_{\qfold,\qrespb}\bigr) \in R_{\qresp} \times R_{\qrespb}$.
  \end{compactenum}
\item $\Recover(\mathsf{st}, \mathsf{ans})$:
  On input the state $\mathsf{st} = (s, i_2)$ and the answer
  $\mathsf{ans} = (\tilde{a}, \tilde{b}) \in R_{\qresp} \times R_{\qrespb}$, the
  recover algorithm proceeds as follows:
  \begin{compactenum}
  \item Compute
    $v = \round{(\qresp/\qrespb) \cdot \tilde{b} - s \tilde{a}}_{\qresp, p} \in R_p$.
  \item Let $j = i_2 \bmod n$ and output the coefficient of $x^j$ in $v$.
  \end{compactenum}
\end{compactitem}
\end{minipage}}
\caption{The \protocol protocol.}
\label{fig:construction}
\end{figure*}

\begin{table}[t]
\centering
\small
\begin{tabular}{@{}lll@{}}
\toprule
Param. & Value & Role \\
\midrule
$n$ & $2048$ & ring LWE dimension \\
$p$ & $2^8$ & plaintext modulus \\
$\qscan$ & $2^{32}$ & SimplePIR scan modulus \\
$\qqry$ & $2^{28}$ & query modulus (rounded) \\
$\qpack$ & $2^{56}$ & ring packing modulus \\
$\qgsw$ & $2^{50}$ & GSW modulus (rounded) \\
$\qfold$ & $q_a q_b \approx 2^{55.9}$ & folding (2 NTT-friendly primes) \\
$\qresp$ & $2^{24}$ & modulus for response mask \\
$\qrespb$ & $2^{16}$ & modulus for response body \\
$\sigma$ & $6.4\sqrt{2\pi}$ & width of error distribution \\
$z_\pk, t_\pk$ & $2^{19}, 2$ & gadget parameters for packing \\
$z_\gsw, t_\gsw$ & $2^{28}, 1$ & gadget parameters for GSW (folding) \\
$\ell_1$ & $2^{17}$ & SimplePIR query dimension \\
\bottomrule
\end{tabular}
\caption{Concrete parameters of \protocol.
These parameters provide $131$ bits of classical security based on the lattice estimator~\cite{APS15} (commit \texttt{67e4e7d})
and an error rate $\delta$ of $\delta \le 2^{-138}$ on databases with up to $2^{48}$ bytes (256~TB).}
\label{tbl:params}
\end{table}

\vheading{Additional protocol optimizations.} Like many prior
works on lattice-based single-server
PIR~\cite{MCR21,spiral22,simplepir23,LMRS24,ypir24,CR25,lehmkuhl25distributional,inspire26,sandwichpir26,reinspire26},
we use two standard optimizations:
\begin{itemize}
  \item \textbf{Pseudorandom masks.}
  The public parameters in \cref{fig:construction} consist of the RLWE masks
  $(\av, \av_\pk, (\tilde{\av}_{\gsw,r})_{r \in [\nu]})$ used for encoding the query.
  These are uniformly random.
  Thus, instead of sampling these
  during $\Setup$ and having the client download them, we can instead derive them
  from a short public seed using either a cryptographic pseudorandom generator
  or cryptographic hash function (which we would model as a random oracle in the security
  analysis). In this work, we use ChaCha20~\cite{Ber08} to expand the seed into the public parameters.

  \item \textbf{Negacyclic $\Am$.} In the offline phase, the server performs the SimplePIR preprocessing by computing
  the matrix $\Hm = \Am \Dm$. Following \cite{ypir24,lehmkuhl25distributional},
  we take the matrix $\Am$ to be a nega-cyclic matrix. This allows us to compute the matrix
  $\Hm = \Am \Dm$ using NTTs as opposed to vanilla matrix multiplication.
  Specifically, the nega-cyclic matrix $\Am \in \Z_q^{n \times mn}$ associated with
  a vector $\av \in R_q^m$ is the matrix such that for every $s \in R$ with coefficient vector $\sv$,
  $\sv^\TT \Am$ is the coefficient vector of $s\av \in R_q^m$ (see~\cite{ypir24} for the explicit
  construction).
\end{itemize}

\subsection{Correctness Analysis}
\label{sec:correctness}
In this section, we give the formal correctness analysis for \protocol
(\cref{fig:construction}).

\begin{theorem}[Correctness]
\label{thm:correctness}
Consider the construction in \cref{fig:construction}.
Suppose $\qfold \ge p \cdot \qresp$. Let $\ell_1 = mn$ and $\ell_2 = 2^\nu n$ be the
database dimensions. Define the following variances:
\begin{align*}
\sigma_{\mathsf{scan}}^2 &= \ell_1 (p/2)^2 \bigl(\sigma^2 + 2\pi (\qscan/2\qqry)^2\bigr), \\
\sigma_{\mathsf{pack}}^2 &= \tfrac{n^2}{4}\bigl(t_\pk z_\pk^2 + (\qpack/z_\pk^{t_\pk})^2\bigr)\sigma^2, \\
\sigma_\gsw^2 &= \sigma^2 + \tfrac{n}{4}\sigma^2 + 2\pi\bigl(\tfrac{1}{4} + (\qpack/2\qgsw)^2\bigr), \\
\sigma_{\mathsf{leaf}}^2 &= \tfrac{n}{4}\sigma^2
  + \bigl(\tfrac{\qfold}{\qpack}\bigr)^2 \Bigl( \bigl(\tfrac{\qpack}{\qscan}\bigr)^2 \sigma_{\mathsf{scan}}^2 + \sigma_{\mathsf{pack}}^2 \Bigr), \\
\sigma_{\mathsf{sel}}^2 &= \tfrac{1}{2} t_\gsw n z_\gsw^2 \sigma_\gsw^2 + \tfrac{1}{4} (\qfold/z_\gsw^{t_\gsw})^2 (n\sigma^2 + 2\pi), \\
\sigma_{\mathsf{fold}}^2 &= \sigma_{\mathsf{leaf}}^2 + \nu \sigma_{\mathsf{sel}}^2, \\
\sigma_{\mathsf{resp}}^2 &= \tfrac{n}{4}\sigma^2 + \bigl(\tfrac{\qresp}{\qfold}\bigr)^2 \sigma_{\mathsf{fold}}^2.
\end{align*}
Finally, let
\[ \tau = \frac{\qresp}{2p} - \frac{\qresp}{2\qrespb} - 1. \]
Then, under the independence heuristic, the construction in \cref{fig:construction}
has correctness error
\[ \delta \le 2\exp\bigl(-\pi \tau^2 / \sigma_{\mathsf{resp}}^2\bigr). \]
\end{theorem}

\begin{proof}
Take any database $\Dm \in \Z_p^{\ell_1 \times \ell_2}$ and any index
$(i_1, i_2) \in [\ell_1] \times [\ell_2]$. Let
$(\pp, \edb) \gets \Setup(1^\lambda, \Dm)$,
$(\mathsf{st}, \mathsf{qu}) \gets \Query(\pp, (i_1, i_2))$, and
$\mathsf{ans} \gets \Answer(\edb, \mathsf{qu})$. These components are constructed
as follows:
\begin{itemize}
\item By construction of $\Setup$, we have
\begin{align*}
  \pp &= (\av, \av_\pk, (\tilde{\av}_{\gsw,r})_{r \in [\nu]}), \\
  \edb &= (\Dm, (\bar{a}_k, \Tm_k)_{k \in [2^\nu]}, (\av_{\gsw,r})_{r \in [\nu]}),
\end{align*}
  where $\av \in R_{\qscan}^m$ and $\Am \in \Z_{\qscan}^{n \times \ell_1}$ is the
  nega-cyclic matrix associated with $\av$. The preprocessed database is
  \[ \Hm = \Am\Dm = [\Hm_0 \mid \cdots \mid \Hm_{2^\nu-1}]. \]
  For each $k \in [2^\nu]$,
  $a^*_k \in R_{\qpack}$ and $\Tm_k \in \Z^{n \times 2t_\pk n}$ are the output mask and the matrix from
  \cref{thm:packing}, where $(\qpack/\qscan) \cdot \Hm_k \in \Z_{\qpack}^{n \times n}$ is the mask of
  the input LWE encodings, $\av_\pk$ is the mask of the packing key, and
  $\bar{a}_k = \round{a^*_k}_{\qpack,\qfold} \in R_{\qfold}$. Finally,
  $\av_{\gsw,r} = \round{\tilde{\av}_{\gsw,r}}_{\qpack,\qfold} \in R_{\qfold}^{2t_\gsw}$ for each $r \in [\nu]$.

\item The query algorithm samples $s \gets D_{R,\sigma}$ and outputs
  $\mathsf{st} = (s, i_2)$ and
  $\mathsf{qu} = (\qv, \bv_\pk, (\bv_{\gsw,r})_{r \in [\nu]})$, where
  $\qv = \round{\tilde{\qv}}_{\qscan,\qqry}$ for
  $\tilde{\qv} = s\av + \ev + \Delta \cdot \uv_{i_1}$ and $\ev \gets D_{R,\sigma}^m$.
  The packing key is $\bv_\pk \gets \mathsf{KeyGen}(s, \av_\pk, \sigma)$, and
  $\bv_{\gsw,r} = \round{\tilde{\bv}_{\gsw,r}}_{\qpack,\qgsw}$ where
  \[ \tilde{\bv}^\TT_{\gsw,r} = s\,\tilde{\av}^\TT_{\gsw,r} + \ev_{\gsw,r}^\TT + k_r \cdot [\, -s\gv_\gsw^\TT \mid \gv_\gsw^\TT \,] \]
  and $\ev_{\gsw,r} \gets D_{R,\sigma}^{2t_\gsw}$. Here,
  $k = \floor{i_2/n} = \sum_{r \in [\nu]} k_r 2^r$.

\item The answer algorithm first computes
  \[ \rv^\TT = (\qscan/\qqry) \cdot \qv^\TT \Dm = [\rv_0^\TT \mid \cdots \mid \rv_{2^\nu-1}^\TT]. \]
  Then it computes the packed encodings
  $\cv^{(0)}_\kappa = (\bar{a}_\kappa, \round{b^*_\kappa}_{\qpack,\qfold})$ for
  $\kappa \in [2^\nu]$, where $b^*_\kappa$ is the ring element with coefficient vector
  \[ \bv^*_\kappa = (\qpack/\qscan) \cdot \rv_\kappa + \Tm_\kappa \bv_\pk. \]
  Finally, it computes the folded encodings
  $\cv^{(r+1)}_h = \Select(\Cm_r, \cv^{(r)}_{2h}, \cv^{(r)}_{2h+1})$ for
  $r \in [\nu]$ and $h \in [2^{\nu-r-1}]$, where
  $\Cm_r = [\av_{\gsw,r} \mid \round{\bv_{\gsw,r}}_{\qgsw,\qfold}]^\TT$. Writing
  $\cv^{(\nu)}_0 = (a^{(\nu)}, b^{(\nu)})$, it outputs
  \[ \mathsf{ans} = (\tilde{a}, \tilde{b}) = (\lfloor{a^{(\nu)} \rceil}_{\qfold,\qresp},
    \lfloor{b^{(\nu)} \rceil}_{\qfold,\qrespb}). \]
\end{itemize}
Write $i_2 = k n + j$ where $k \in [2^\nu]$ and $j < n$. For each $\kappa \in [2^\nu]$, let
$\mu_\kappa = \sum_{w \in [n]} \Dm_{i_1, n\kappa+w}\, x^w \in R$ be the
polynomial whose coefficients are the entries of row $i_1$ in the $\ord{\kappa}$
block of columns of $\Dm$. In this case, the $\ord{j}$ coefficient of $\mu_k$ is
precisely the database record $\Dm_{i_1, i_2}$. Since the entries of $\Dm$ lie in $[-p/2, p/2)$,
$\|\mu_\kappa\| \le p/2$. We now consider each step of the answer algorithm, and
then the output of $\Recover(\mathsf{st}, \mathsf{ans})$.
\begin{itemize}
\item \textbf{Scan:} Identify $\tilde{\qv}$, $\qv$, and $\ev$ with their coefficient
  vectors in $\Z^{\ell_1}$. By construction,
  $\sv^\TT \Am$ is the coefficient vector of $s\av$,
  where $\sv \in \Z^n$ is the coefficient vector of $s$.
  This means
  \[ \tilde{\qv}^\TT = \sv^\TT \Am + \ev^\TT + \Delta \cdot \uv_{i_1}^\TT. \]
  Since rounding acts component-wise,
  $(\qscan/\qqry) \cdot \qv = \tilde{\qv} + \boldsymbol{\varepsilon}_{\mathsf{qry}}$ where
  $\|\boldsymbol{\varepsilon}_{\mathsf{qry}}\| \le \qscan/(2\qqry)$. Hence,
  \[ \rv^\TT = \sv^\TT \Hm + \Delta \cdot \uv_{i_1}^\TT \Dm + \ev_{\mathsf{scan}}^\TT \in \Z_{\qscan}^{\ell_2}, \]
  where $\ev_{\mathsf{scan}}^\TT = (\ev + \boldsymbol{\varepsilon}_{\mathsf{qry}})^\TT \Dm$.
  Thus, $(\Hm, \rv^\TT)$ is an LWE encoding of $\Delta \cdot \uv_{i_1}^\TT \Dm$
  under $\sv$ with error $\ev_{\mathsf{scan}}^\TT$.
  Next, the entries of $\ev$ are subgaussian with parameter
  $\sigma$. Under the independence heuristic, the entries of
  $\boldsymbol{\varepsilon}_{\mathsf{qry}}$ are independent, zero-mean, and
  subgaussian with parameter $\sqrt{2\pi}\,\qscan/(2\qqry)$. Each column of
  $\Dm$ has $\ell_1$ entries bounded by $p/2$, so each entry of
  $\ev_{\mathsf{scan}}$ is subgaussian with variance at most
  $\sigma_{\mathsf{scan}}^2$.

\item \textbf{Pack:} Take any $\kappa \in [2^\nu]$, and let
  $\ev_{\mathsf{scan},\kappa}$ be the $\ord{\kappa}$ block of $\ev_{\mathsf{scan}}$.
  Since $\qpack \ge \qscan$ and both are powers of two, the lifted encoding
  $\frac{\qpack}{\qscan} \cdot (\Hm_\kappa, \rv_\kappa^\TT)$ is an LWE encoding
  modulo $\qpack$ of the coefficient vector of
  $\frac{\qpack}{\qscan}\Delta \cdot \mu_\kappa = \frac{\qpack}{p} \cdot \mu_\kappa$
  under $\sv$ with error
  $\frac{\qpack}{\qscan}\ev_{\mathsf{scan},\kappa}$. Since $n$ divides
  $\qpack/\qscan$, every entry of its mask is a multiple of $n$. By \cref{thm:packing},
  this means $(a^*_\kappa, b^*_\kappa)$ is an RLWE encoding of
  $(\qpack/p) \cdot \mu_\kappa$ under $s$ with an error term whose variance is
  at most $(\qpack/\qscan)^2 \sigma_{\mathsf{scan}}^2 + \sigma_{\mathsf{pack}}^2$.
  Since $p$ divides $\qpack$, we can appeal to \cref{lem:modswitch}
  (with $q = \qpack$ and $q_1 = q_2 = \qfold$)
  and conclude that $\cv^{(0)}_\kappa$ is an RLWE encoding of
  $\lfloor \qfold/p \rfloor \mu_\kappa$ under $s$ with error
  $e_{1,\kappa} + e_{2,\kappa}$. Here, $e_{1,\kappa}$ is the term $e_1$ from
  \cref{lem:modswitch}, so
  \[ \|e_{1,\kappa}\| \le \frac{1}{2}\bigl(1 + (\qfold \bmod p)\bigr), \]
  and $e_{2,\kappa}$ is the sum of the term $e_2$ from \cref{lem:modswitch} and the
  scaled input error $(\qfold/\qpack) \cdot e^*_\kappa$, where $e^*_\kappa$ is the error
  of $(a^*_\kappa, b^*_\kappa)$. Under the independence heuristic,
  the coefficients of $e_{2,\kappa}$ are subgaussian with variance at most
  $\sigma_{\mathsf{leaf}}^2$.

\item \textbf{Fold:} We first show that each $\Cm_r$ is a GSW encoding of $k_r$
  modulo $\qfold$. Let
  \[ \Cm^*_r = [\tilde{\av}_{\gsw,r} \mid (\qpack/\qgsw) \cdot \bv_{\gsw,r}]^\TT \in R_{\qpack}^{2 \times 2t_\gsw}. \]
  Then 
  \[ \Cm_r = \round{\Cm^*_r}_{\qpack,\qfold}. \] 
  By construction,
  \[ (\qpack/\qgsw) \cdot \bv_{\gsw,r} = \tilde{\bv}_{\gsw,r} + \boldsymbol{\varepsilon}_{\mathsf{qry},r}, \]
  where $\boldsymbol{\varepsilon}_{\mathsf{qry},r} \in (\mathbb{Q}[x]/(x^n+1))^{2t_\gsw}$ and
  $\norm{\boldsymbol{\varepsilon}_{\mathsf{qry},r}} \le \qpack/(2\qgsw)$. Thus, $\Cm^*_r$ is
  a GSW encoding of $k_r$ modulo $\qpack$ (\cref{def:gsw}) with error
  $\ev_{\gsw,r} + \boldsymbol{\varepsilon}_{\mathsf{qry},r}$.

  \medskip

  In the remainder of the
  analysis, we consider expressions over $\mathbb{Q}[x]/(x^n+1)$ modulo $\qfold$. For ease of notation,
  we will write $\bar{\sv} = (-s, 1)^\TT$, $t = t_\gsw$, and $z = z_\gsw$. First, by construction of $\Cm_r$,
  we can write
  \[ \Cm_r = \begin{bmatrix}
      (\qfold/\qpack)\tilde{\av}^\TT_{\gsw,r} + \boldsymbol{\varepsilon}_{a,r}^\TT \\
      (\qfold/\qgsw)\bv^\TT_{\gsw,r} + \boldsymbol{\varepsilon}_{b,r}^\TT
    \end{bmatrix} \in R_{\qfold}^{2 \times 2t}, \]
  where $\boldsymbol{\varepsilon}_{a,r}, \boldsymbol{\varepsilon}_{b,r} \in (\mathbb{Q}[x]/(x^n+1))^{2t}$ and
  $\norm{\boldsymbol{\varepsilon}_{a,r}}, \norm{\boldsymbol{\varepsilon}_{b,r}} \le 1/2$.
  Working over the rationals, this means
  \begin{align*}
  \bar{\sv}^\TT \Cm_r
    &= -s\bigl(\tfrac{\qfold}{\qpack}\tilde{\av}^\TT_{\gsw,r} + \boldsymbol{\varepsilon}_{a,r}^\TT\bigr)
       + \tfrac{\qfold}{\qgsw}\bv^\TT_{\gsw,r} + \boldsymbol{\varepsilon}_{b,r}^\TT \\
    &= \tfrac{\qfold}{\qpack}\bigl(-s\tilde{\av}^\TT_{\gsw,r} + \tfrac{\qpack}{\qgsw}\bv^\TT_{\gsw,r}\bigr)
       + \boldsymbol{\varepsilon}_{b,r}^\TT - s\boldsymbol{\varepsilon}_{a,r}^\TT \\
    &= \tfrac{\qfold}{\qpack}\bigl(-s\tilde{\av}^\TT_{\gsw,r} + \tilde{\bv}^\TT_{\gsw,r}
       + \boldsymbol{\varepsilon}_{\mathsf{qry},r}^\TT\bigr) \\
    &\qquad + \boldsymbol{\varepsilon}_{b,r}^\TT - s\boldsymbol{\varepsilon}_{a,r}^\TT \\
    &= \tfrac{\qfold}{\qpack}\bigl(k_r \cdot \bar{\sv}^\TT \Gm_\gsw + \ev_{\gsw,r}^\TT
       + \boldsymbol{\varepsilon}_{\mathsf{qry},r}^\TT\bigr) \\
    &\qquad + \boldsymbol{\varepsilon}_{b,r}^\TT - s\boldsymbol{\varepsilon}_{a,r}^\TT \\
    &= k_r \cdot \tfrac{\qfold}{\qpack} \bar{\sv}^\TT \Gm_\gsw + \tilde{\ev}_r^\TT \pmod{\qfold}.
  \end{align*}
  Here, the third and fourth equalities use the fact  that
  \begin{align*}
    (\qpack/\qgsw) \cdot \bv_{\gsw,r} &= \tilde{\bv}_{\gsw,r} + \boldsymbol{\varepsilon}_{\mathsf{qry},r} \\
    \tilde{\bv}^\TT_{\gsw,r} &= s\,\tilde{\av}^\TT_{\gsw,r} + \ev_{\gsw,r}^\TT + k_r \cdot \bar{\sv}^\TT \Gm_\gsw.
  \end{align*}
  Both relations hold modulo $\qpack$, so after scaling by $\qfold/\qpack$ they
  hold modulo $\qfold$. In the final expression,
  $\tilde{\ev}_r^\TT = \tfrac{\qfold}{\qpack}(\ev_{\gsw,r} + \boldsymbol{\varepsilon}_{\mathsf{qry},r})^\TT + \boldsymbol{\varepsilon}_{b,r}^\TT - s\boldsymbol{\varepsilon}_{a,r}^\TT$.
  We model $\boldsymbol{\varepsilon}_{\mathsf{qry},r}$ and
  $\boldsymbol{\varepsilon}_{b,r}$ as zero-mean and independent of
  $\ev_{\gsw,r}$. The mask $\tilde{\av}_{\gsw,r}$, and thus
  $\boldsymbol{\varepsilon}_{a,r}$, is sampled in $\Setup$, independently of $s$,
  so $s\boldsymbol{\varepsilon}_{a,r}$ has variance at most $n\sigma^2/4$. Since
  $\qfold < \qpack$, the coefficients of $\tilde{\ev}_r$ are therefore subgaussian
  with variance at most
  \[ \bigl(\tfrac{\qfold}{\qpack}\bigr)^2 \bigl(\sigma^2 + 2\pi (\qpack/2\qgsw)^2\bigr) + \tfrac{n}{4}\sigma^2 + \tfrac{2\pi}{4} \le \sigma_\gsw^2. \]

  Next, we analyze a single selection. Take any $r \in [\nu]$ and let
  $\hat{\cv}_0, \hat{\cv}_1 \in R_{\qfold}^2$ be RLWE encodings of
  $\hat{\mu}_0, \hat{\mu}_1$ under $s$ with errors $\hat{e}_0, \hat{e}_1$. Let
  $(a, b) = \hat{\cv}_1 - \hat{\cv}_0$ and
  $\dv = \Gm_\gsw^{-1}(a, b) = (\dv_a, \dv_b) \in R^{2t}$, where
  $\dv_a, \dv_b \in R^t$ are the digits in the decomposition of $a$ and $b$. By definition of the
  decomposition, $\norm{\dv} \le z/2$, and
  \begin{align*}
    (\qfold/z^t) [1, z, \ldots, z^{t-1}] \cdot \dv_a &= a + \delta_a \pmod{\qfold}, \\
    (\qfold/z^t) [1, z, \ldots, z^{t-1}] \cdot \dv_b &= b + \delta_b \pmod{\qfold},
  \end{align*}
  where $\norm{\delta_a}, \norm{\delta_b} \le \qfold/(2z^t)$. Since
  $(\qfold/\qpack)\gv_\gsw^\TT = (\qfold/z^t) [1, z, \ldots, z^{t-1}]$,
  \begin{align*}
  \tfrac{\qfold}{\qpack} \bar{\sv}^\TT \Gm_\gsw \dv &= -s(a + \delta_a) + (b + \delta_b) \\
    &= (\hat{\mu}_1 - \hat{\mu}_0) + (\hat{e}_1 - \hat{e}_0) \\
    &\quad + (\delta_b - s\delta_a) \pmod{\qfold}.
  \end{align*}
  Therefore,
  \[ \bar{\sv}^\TT \cdot \Select(\Cm_r, \hat{\cv}_0, \hat{\cv}_1) = \hat{\mu}_{k_r} + \hat{e}_{k_r} + e_{\mathsf{sel}} \pmod{\qfold}, \]
  where $e_{\mathsf{sel}} = k_r(\delta_b - s\delta_a) + \tilde{\ev}_r^\TT \dv$.
  Since every other term in this equation is in $R$, so is $e_{\mathsf{sel}}$.
  The term $\tilde{\ev}_r^\TT \dv$ is a sum of $2t$ products of polynomials, each
  with coefficients bounded by $z/2$, so its coefficients have variance at most
  $2t \cdot n (z/2)^2 \sigma_\gsw^2$. Similarly, $\delta_b$ has variance at most
  $2\pi (\qfold/2z^t)^2$, and $s\delta_a$ has variance at most
  $n (\qfold/2z^t)^2 \sigma^2$. Thus, $\Select(\Cm_r, \hat{\cv}_0, \hat{\cv}_1)$
  is an RLWE encoding of $\hat{\mu}_{k_r}$ under $s$ with error
  $\hat{e}_{k_r} + e_{\mathsf{sel}}$, where the coefficients of
  $e_{\mathsf{sel}}$ have variance at most
  \[ 2t \cdot n(z/2)^2\sigma_\gsw^2 + 2\pi(\qfold/2z^t)^2 + n(\qfold/2z^t)^2\sigma^2 = \sigma_{\mathsf{sel}}^2. \]

  We now show by induction on $r$ that for all $r \in [\nu + 1]$ and
  $h \in [2^{\nu - r}]$, the encoding $\cv^{(r)}_h$ is an RLWE encoding of
  $\lfloor \qfold/p \rfloor \mu_\kappa$ under $s$ with error
  $e_{1,\kappa} + e^{(r)}_{2,h}$, where $\kappa = 2^r h + (k \bmod 2^r)$ and the
  coefficients of $e^{(r)}_{2,h}$ are subgaussian with variance at most
  $\sigma_{\mathsf{leaf}}^2 + r \sigma_{\mathsf{sel}}^2$. For $r = 0$, this follows from the
  analysis of the pack step (with $e^{(0)}_{2,h} = e_{2,h}$). Suppose it holds for
  some $r < \nu$, and take any $h \in [2^{\nu - r - 1}]$. By the analysis of a single
  selection, $\cv^{(r+1)}_h = \Select(\Cm_r, \cv^{(r)}_{2h}, \cv^{(r)}_{2h+1})$
  is an RLWE encoding of the message of $\cv^{(r)}_{2h + k_r}$, with the error of
  $\cv^{(r)}_{2h + k_r}$ plus $e_{\mathsf{sel}}$. By the inductive hypothesis,
  $\cv^{(r)}_{2h + k_r}$ encodes $\lfloor \qfold/p \rfloor \mu_\kappa$ for
  \[ \kappa = 2^r(2h + k_r) + (k \bmod 2^r) = 2^{r+1} h + (k \bmod 2^{r+1}), \]
  and the claim follows (under the independence heuristic, $e_{\mathsf{sel}}$
  is independent of the error of $\cv^{(r)}_{2h + k_r}$). Since $k < 2^\nu$,
  taking $r = \nu$ and $h = 0$ shows that $\cv^{(\nu)}_0$ is an RLWE encoding of
  $\lfloor \qfold/p \rfloor \mu_k$ under $s$ with error
  $e_{1,k} + e^{(\nu)}_{2,0}$, where the coefficients of $e^{(\nu)}_{2,0}$ are
  subgaussian with variance at most
  $\sigma_{\mathsf{leaf}}^2 + \nu\sigma_{\mathsf{sel}}^2 = \sigma_{\mathsf{fold}}^2$.

\item \textbf{Modulus switch:} The answer
  $\mathsf{ans} = (\tilde{a}, \tilde{b}) = (\lfloor{a^{(\nu)} \rceil}_{\qfold,\qresp}, \lfloor{b^{(\nu)} \rceil}_{\qfold,\qrespb})$
  is obtained by applying modulus switching. By \cref{lem:modswitch}
  (with $q = \qfold$, $q_1 = \qresp$, $q_2 = \qrespb$, and input error
  $e_{1,k} + e^{(\nu)}_{2,0}$), and since $p$ divides $\qresp$,
  \[ \tfrac{\qresp}{\qrespb} \cdot \tilde{b} - s \tilde{a} = \tfrac{\qresp}{p} \cdot \mu_k + e_{\mathsf{det}} + e_{\mathsf{rand}} \pmod{\qresp}, \]
  where $e_{\mathsf{det}} = e_1 + (\qresp/\qfold) \cdot e_{1,k}$ and
  $e_{\mathsf{rand}} = e_2 + (\qresp/\qfold) \cdot e^{(\nu)}_{2,0}$, with $e_1, e_2$ the
  terms from \cref{lem:modswitch}. Since $p$ divides $\qresp$,
  $\|e_1\| \le \frac{\qresp}{2\qrespb} + \frac{\qresp}{2\qfold}(\qfold \bmod p)$.
  Under the independence heuristic, the coefficients of $e_{\mathsf{rand}}$ are
  subgaussian with variance at most
  $\frac{n}{4}\sigma^2 + (\qresp/\qfold)^2 \sigma_{\mathsf{fold}}^2 = \sigma_{\mathsf{resp}}^2$.
  Moreover,
  \begin{align*}
  \|e_{\mathsf{det}}\| &\le \frac{\qresp}{2\qrespb} + \frac{\qresp}{\qfold}\bigl(\tfrac{1}{2} + (\qfold \bmod p)\bigr) \\
    &\le \frac{\qresp}{2p} - \tau,
  \end{align*}
  where the last step uses $\qfold \bmod p \le p - 1$ and $\qfold \ge p \cdot \qresp$, so that
  $\frac{\qresp}{\qfold}\bigl(\frac{1}{2} + (\qfold \bmod p)\bigr) < \frac{p \cdot \qresp}{\qfold} \le 1$.
\end{itemize}
Finally, consider the output of $\Recover(\mathsf{st}, \mathsf{ans})$, which computes
$v = \round{(\qresp/\qrespb) \cdot \tilde{b} - s\tilde{a}}_{\qresp,p}$ and outputs
the $\ord{j}$ coefficient of $v$. By \cref{lem:decode}, the
$\ord{j}$ coefficient of $v$ is the $\ord{j}$ coefficient of $\mu_k$, which is
$\Dm_{i_1, i_2}$, whenever the $\ord{j}$ coefficient of
$e_{\mathsf{det}} + e_{\mathsf{rand}}$ has magnitude less than $\qresp/(2p)$. Since
$\|e_{\mathsf{det}}\| \le \qresp/(2p) - \tau$, this holds whenever the $\ord{j}$
coefficient of $e_{\mathsf{rand}}$ has magnitude less than $\tau$. By a
subgaussian tail bound, this fails with probability at most
$2\exp(-\pi \tau^2/\sigma_{\mathsf{resp}}^2)$, and the claim follows.
\end{proof}

\subsection{Security Analysis}
\label{sec:security-formal}
In this section, we give the formal security proof for \protocol (\cref{fig:construction}).
We start by stating the pseudorandomness property we rely on in the security analysis:

\begin{definition}[Pseudorandomness Given the Packing Key~{\cite[Definition 2.10, adapted]{ypir24}}]
\label{def:pack-security}
Let $\lambda$ be a security parameter. Let $n = n(\lambda)$ be a power of two,
$m = m(\lambda)$, $q = q(\lambda)$, and $\sigma = \sigma(\lambda)$ be lattice parameters. Let
$(\mathsf{KeyGen}, \mathsf{Pack})$ be the ring packing algorithms from \cref{thm:packing}
with gadget length $t$. For a bit $\beta \in \{0,1\}$ and
an adversary $\mathcal{A}$, let
\[ W_\beta := \Pr\left[ \mathcal{A}(1^\lambda, \av_\pk, \bv_\pk, \av, \tv_\beta) = 1 \right], \]
where $s \leftarrow D_{R,\sigma}$, $\av_\pk \getsr R_q^{2t}$,
$\bv_\pk \leftarrow \mathsf{KeyGen}(s, \av_\pk, \sigma)$, $\av \getsr R_q^m$,
$\ev \leftarrow D_{R,\sigma}^m$, $\tv_0 = s\av + \ev$, and
$\tv_1 \getsr R_q^m$. We say that pseudorandomness holds given the packing key
if for all efficient adversaries $\mathcal{A}$, $|W_0 - W_1| = \negl(\lambda)$. We often refer to $m = m(\lambda)$
as the number of samples.
\end{definition}

The works of \cite{ypir24,inspire26,reinspire26} show that under the key-dependent pseudorandomness
assumption on RLWE encodings (cf. \cite[Definition~A.1]{ypir24}), \cref{def:pack-security} holds. As discussed
previously, key-dependent pseudorandomness is analogous to the circular security assumptions used
in lattice-based homomorphic encryption~\cite{Gen09,BV11,BGV12,Bra12} and RLWE-based PIR
schemes~\cite{ACLS18,AYAAG21,MCR21,spiral22,LMRS24,ypir24,respire24,inspire26,LWZ26,sandwichpir26,reinspire26}.

\begin{theorem}[Query Privacy]
\label{thm:privacy}
Suppose pseudorandomness holds given the packing key (\cref{def:pack-security})
with ring dimension $n$, modulus $q = \qpack$, error width $\sigma$, packing gadget
decomposition base $z_\pk$ and length $t = t_\pk$, and
$m_{\mathsf{tot}} = \ell_1/n + 2t_\gsw\nu$ samples. Then the construction in
\cref{fig:construction} satisfies query privacy (\cref{def:pir}).
\end{theorem}

\begin{figure}[t]
\centering
\framebox{\begin{minipage}{0.95\columnwidth}
\small
\textbf{$\mathsf{Hyb}_0^{(\beta)}$:} This is the real experiment $\mathsf{Expt}_\beta$.
\begin{compactenum}
\item Algorithm $\mathcal{A}$ starts by outputting the database $\Dm \in \Z_p^{\ell_1 \times \ell_2}$.
\item The
  challenger samples $\tilde{\av} \getsr R_{\qpack}^m$,
  $\av_\pk \getsr R_{\qpack}^{2t_\pk}$, and
  $\tilde{\av}_{\gsw,r} \getsr R_{\qpack}^{2t}$ for $r \in [\nu]$, sets
  $\av = \tilde{\av} \bmod \qscan$, and
  gives $\pp = (\av, \av_\pk, (\tilde{\av}_{\gsw,r})_{r \in [\nu]})$ to
  $\mathcal{A}$.
\item Algorithm $\mathcal{A}$ outputs a pair of indices $\mathsf{idx}_0, \mathsf{idx}_1$.

\item Let
  $(i_1, i_2) = \mathsf{idx}_\beta$ and $k_r = k_r(\mathsf{idx}_\beta)$. The
  challenger samples $s \leftarrow D_{R,\sigma}$,
  $\ev \leftarrow D_{R,\sigma}^m$, and
  $\ev_{\gsw,r} \leftarrow D_{R,\sigma}^{2t}$ for $r \in [\nu]$, and computes:
  \begin{compactitem}
  \item \emph{SimplePIR query:}
    $\tilde{\qv} = s\av + \ev + \Delta \cdot \uv_{i_1} \in R_{\qscan}^m$.
  \item \emph{Packing key:}
    $\bv_\pk \leftarrow \mathsf{KeyGen}(s, \av_\pk, \sigma) \in R_{\qpack}^{2t_\pk}$.
  \item \emph{GSW bodies:} for $r \in [\nu]$ and $i \in [t]$,
    \begin{align*}
    \tilde{b}_{r,i} &= s \tilde{a}_{r,i} + e_{r,i} - k_r g_i s \in R_{\qpack}, \\
    \tilde{b}_{r,t+i} &= s \tilde{a}_{r,t+i} + e_{r,t+i} + k_r g_i \in R_{\qpack}.
    \end{align*}
  \end{compactitem}
  It sets $\qv = \round{\tilde{\qv}}_{\qscan,\qqry}$ and
  $\bv_{\gsw,r} = \round{\tilde{\bv}_{\gsw,r}}_{\qpack,\qgsw}$ for $r \in [\nu]$, and gives
  $\mathsf{qu} = (\qv, \bv_\pk, (\bv_{\gsw,r})_{r \in [\nu]})$ to $\mathcal{A}$.
\item Algorithm $\mathcal{A}$ outputs a bit  $\beta' \in \{0,1\}$, which is the output of the
  experiment.
\end{compactenum}

\medskip
\textbf{$\mathsf{Hyb}_1^{(\beta)}$}: Same as $\mathsf{Hyb}_0^{(\beta)}$, except
that in Step~4 the challenger samples the SimplePIR query and the GSW bodies
uniformly (changes highlighted):
\begin{compactitem}
\item \emph{SimplePIR query:}
  \hybdiff{$\tilde{\qv} \getsr R_{\qscan}^m$}.
\item \emph{Packing key:} same as before.
\item \emph{GSW bodies:} for $r \in [\nu]$ and $i \in [2t]$,
  \hybdiff{$\tilde{b}_{r,i} \getsr R_{\qpack}$}.
\end{compactitem}
\end{minipage}}
\caption{The hybrid experiments in the proof of \cref{thm:privacy}. We define the notation
at the beginning of the proof.}
\label{fig:privacy-hybrids}
\end{figure}

\begin{proof}
Let $m = \ell_1/n$ and $t = t_\gsw$. Then
$m_{\mathsf{tot}} = m + 2t\nu$, and write
$\gv_\gsw = (g_0, \ldots, g_{t-1}) \in \Z^t$. For an index
$\mathsf{idx} = (i_1, i_2) \in [\ell_1] \times [\ell_2]$, let
$k = \floor{i_2/n} \in [2^\nu]$ as in \cref{fig:construction}, and let
$k_r(\mathsf{idx}) \in \{0,1\}$ denote the $\ord{r}$ bit of $k$. We write
$\tilde{\av}_{\gsw,r} = (\tilde{a}_{r,0}, \ldots, \tilde{a}_{r,2t-1}) \in R_{\qpack}^{2t}$ and
similarly for $\tilde{\bv}_{\gsw,r}$ and $\ev_{\gsw,r}$.

We proceed with a hybrid argument. We refer to \cref{fig:privacy-hybrids} for the formal specification
of our hybrid experiments. In $\mathsf{Expt}_\beta$, the challenger gives
both $\pp$ and $\edb$ to the adversary. Since $\edb$ is a deterministic function of
$\pp$ and $\Dm$ (see $\Setup$ in \cref{fig:construction}), the adversary can
compute $\edb$ on its own, so for ease of exposition, we write the hybrids to have the challenger
only provide $\pp$ to $\mathcal{A}$.
For an experiment $\mathsf{Hyb}$, we write $\mathsf{Hyb}(\mathcal{A})$ to denote its
output with adversary $\mathcal{A}$. We now show that each adjacent pair of
experiments is indistinguishable.

\begin{lemma}
\label{lem:privacy-hyb01}
Suppose pseudorandomness holds given the packing key (\cref{def:pack-security})
for $m_{\mathsf{tot}} = \ell_1/n + 2t_\gsw\nu$ samples. Then for every efficient adversary $\mathcal{A}$ and
every $\beta \in \{0,1\}$, there exists an efficient adversary $\mathcal{B}$
such that
\begin{align*}
&\bigl|\Pr[\mathsf{Hyb}_0^{(\beta)}(\mathcal{A}) = 1] - \Pr[\mathsf{Hyb}_1^{(\beta)}(\mathcal{A}) = 1]\bigr| \\
&\quad = 2^\nu \cdot |W_0 - W_1|,
\end{align*}
where $W_0, W_1$ are as in \cref{def:pack-security}.
\end{lemma}
\begin{proof}
The difficulty is that the masks $\tilde{a}_{r,i}$ appear in $\pp$, which
the adversary sees before it chooses the indices, while the bodies $\tilde{b}_{r,i}$
for $i \in [t]$ depend on the selector bits $k_r$ through the term
$-k_r g_i s$. We handle this by writing
$s \tilde{a}_{r,i} - k_r g_i s = s(\tilde{a}_{r,i} - k_r g_i)$ and having the
reduction guess the bits $k_r$ in advance. Algorithm $\mathcal{B}$ works as
follows:
\begin{enumerate}
\item At the beginning of the game, $\mathcal{B}$ receives a challenge
  $(1^\lambda, \av_\pk, \bv_\pk, \hat{\av}, \hat{\tv})$ where
  $\av_\pk, \bv_\pk \in R_{\qpack}^{2t_\pk}$ and $\hat{\av}, \hat{\tv} \in R_{\qpack}^{m_{\mathsf{tot}}}$.
  It parses $\hat{\av}$ as
  $(\hat{\av}_{\mathsf{scan}}, (\hat{a}_{r,i})_{r \in [\nu], i \in [2t]})$ with
  $\hat{\av}_{\mathsf{scan}} \in R_{\qpack}^m$, and similarly parses $\hat{\tv}$ as
  $(\hat{\tv}_{\mathsf{scan}}, (\hat{t}_{r,i})_{r \in [\nu], i \in [2t]})$.
\item Algorithm $\mathcal{B}$ runs $\mathcal{A}(1^\lambda)$ to obtain a database
  $\Dm$. It samples a guess $\tilde{k}_r \getsr \{0,1\}$ for each
  $r \in [\nu]$. It sets $\av = \hat{\av}_{\mathsf{scan}} \bmod \qscan \in R_{\qscan}^m$,
  and for each
  $r \in [\nu]$ and $i \in [t]$,
  \begin{align*}
    \tilde{a}_{r,i} &= \hat{a}_{r,i} + \tilde{k}_r g_i \in R_{\qpack}, \\
    \tilde{a}_{r,t+i} &= \hat{a}_{r,t+i} \in R_{\qpack}.
  \end{align*}
  It gives $\pp = (\av, \av_\pk, (\tilde{\av}_{\gsw,r})_{r \in [\nu]})$
  to $\mathcal{A}$.
\item When $\mathcal{A}$ outputs indices $\mathsf{idx}_0, \mathsf{idx}_1$,
  algorithm $\mathcal{B}$ sets $(i_1, i_2) = \mathsf{idx}_\beta$ and
  $k_r = k_r(\mathsf{idx}_\beta)$. If $k_r \ne \tilde{k}_r$ for some
  $r \in [\nu]$, then $\mathcal{B}$ halts with output $0$.
  Otherwise, it sets
  $\tilde{\qv} = (\hat{\tv}_{\mathsf{scan}} \bmod \qscan) + \Delta \cdot \uv_{i_1} \in R_{\qscan}^m$,
  and for each $r \in [\nu]$ and
  $i \in [t]$,
  \begin{align*}
    \tilde{b}_{r,i} &= \hat{t}_{r,i} \in R_{\qpack}, \\
    \tilde{b}_{r,t+i} &= \hat{t}_{r,t+i} + k_r g_i \in R_{\qpack}.
  \end{align*}
  It computes $\qv$ and $(\bv_{\gsw,r})_{r \in [\nu]}$ from these values as in
  $\mathsf{Hyb}_0^{(\beta)}$, and gives
  $\mathsf{qu} = (\qv, \bv_\pk, (\bv_{\gsw,r})_{r \in [\nu]})$ to $\mathcal{A}$.
\item Algorithm $\mathcal{B}$ outputs whatever $\mathcal{A}$ outputs.
\end{enumerate}
Let $\mathsf{E}$ be the event that $\tilde{k}_r = k_r(\mathsf{idx}_\beta)$ for all
$r \in [\nu]$. In both experiments in
\cref{def:pack-security}, the components of $\hat{\av}$ are uniform and independent,
so the masks $\av$ and $\tilde{a}_{r,i}$ are uniform over $R_{\qscan}^m$ and
$R_{\qpack}$, respectively, and independent of the guesses
$(\tilde{k}_r)_{r \in [\nu]}$. Here, we are implicitly using the fact that
$\qscan$ divides $\qpack$, so reducing a uniform element of $R_{\qpack}$ modulo
$\qscan$ gives a uniform element of $R_{\qscan}$, and that
$a \mapsto a + \tilde{k}_r g_i$ is a bijection on $R_{\qpack}$. Thus,
the public parameters $\pp$ are distributed exactly as in $\mathsf{Hyb}_0^{(\beta)}$ and
$\mathsf{Hyb}_1^{(\beta)}$, and the indices $\mathsf{idx}_0, \mathsf{idx}_1$ that
$\mathcal{A}$ outputs are independent of the guesses. Consequently,
$\Pr[\mathsf{E}] = 2^{-\nu}$ in both cases, and conditioning on $\mathsf{E}$
does not change the joint distribution of the adversary's view (or outputs).
Suppose event $\ms{E}$ occurs. We now consider the two cases:
\begin{itemize}
\item Suppose $\hat{\tv} = s\hat{\av} + \hat{\ev}$ where $s \leftarrow D_{R,\sigma}$ and
  $\hat{\ev} \leftarrow D_{R,\sigma}^{m_{\mathsf{tot}}}$, and parse $\hat{\ev}$ as
  $(\ev, (e_{r,i})_{r \in [\nu], i \in [2t]})$ with $\ev \in R^m$.
  Since $\qscan$ divides $\qpack$,
  $\hat{\tv}_{\mathsf{scan}} \bmod \qscan = s\av + \ev \in R_{\qscan}^m$, so
  $\tilde{\qv} = s\av + \ev + \Delta \cdot \uv_{i_1}$. Since event $\mathsf{E}$
  occurs, for each $r \in [\nu]$ and $i \in [t]$,
  \begin{align*}
  \tilde{b}_{r,i} &= s \hat{a}_{r,i} + e_{r,i} = s (\tilde{a}_{r,i} - k_r g_i) + e_{r,i} \\
           &= s \tilde{a}_{r,i} + e_{r,i} - k_r g_i s, \\
  \tilde{b}_{r,t+i} &= s \tilde{a}_{r,t+i} + e_{r,t+i} + k_r g_i.
  \end{align*}
  Finally, $\bv_\pk = \mathsf{KeyGen}(s, \av_\pk, \sigma)$ for the same secret $s$.
  Thus, $\mathcal{B}$ perfectly simulates $\mathsf{Hyb}_0^{(\beta)}$.
\item Suppose $\hat{\tv} \getsr R_{\qpack}^{m_{\mathsf{tot}}}$, independent of $\hat{\av}$, $s$,
  and $\bv_\pk$. Then $\hat{\tv}_{\mathsf{scan}} \bmod \qscan$ is uniform over
  $R_{\qscan}^m$, so $\tilde{\qv}$ is uniform over $R_{\qscan}^m$. Similarly, each
  $\tilde{b}_{r,i}$ is uniform over $R_{\qpack}$. These values are independent of each
  other and of $\pp$, and $\bv_\pk = \mathsf{KeyGen}(s, \av_\pk, \sigma)$. Thus,
  $\mathcal{B}$ perfectly simulates $\mathsf{Hyb}_1^{(\beta)}$.
\end{itemize}
If $\mathsf{E}$ does not hold, then $\mathcal{B}$ outputs $0$ in both cases. Thus,
\begin{align*}
W_0 &= 2^{-\nu} \cdot \Pr[\mathsf{Hyb}_0^{(\beta)}(\mathcal{A}) = 1], \\
W_1 &= 2^{-\nu} \cdot \Pr[\mathsf{Hyb}_1^{(\beta)}(\mathcal{A}) = 1],
\end{align*}
and the claim follows.
\end{proof}

\begin{lemma}
\label{lem:privacy-hyb1}
For every adversary $\mathcal{A}$,
$\Pr[\mathsf{Hyb}_1^{(0)}(\mathcal{A}) = 1] = \Pr[\mathsf{Hyb}_1^{(1)}(\mathcal{A}) = 1]$.
\end{lemma}
\begin{proof}
In $\mathsf{Hyb}_1^{(\beta)}$, the public parameters $\pp$ do not depend
on $\beta$. In the query, both $\qv$ and $(\bv_{\gsw,r})_{r \in [\nu]}$ are fixed
public functions of the uniform values $\tilde{\qv}$ and
$(\tilde{\bv}_{\gsw,r})_{r \in [\nu]}$, which are sampled independently of
$\mathsf{idx}_\beta$. Finally, $\bv_\pk \leftarrow \mathsf{KeyGen}(s, \av_\pk, \sigma)$
depends only on $s$ and $\av_\pk$. Thus, the view of $\mathcal{A}$ is
independent of $\beta$, and the two experiments are identically distributed.
\end{proof}

\noindent Combining \cref{lem:privacy-hyb01,lem:privacy-hyb1}, 
the claim now follows by a standard hybrid argument.
\end{proof}

\paragraph{Parameter instantiations.}
We choose our parameters to target a correctness error of at most $2^{-128}$ as well as a security
level of at least $128$ bits of classical security (as estimated by the Lattice Estimator~\cite{APS15}).
We give the parameter instantiation we use for our experimental evaluation in 
\cref{tbl:params}. This choice of parameters provides 131 bits of classical security and
the overall error rate $\delta$ satisfies $\delta \le 2^{-138}$ for databases with up to $2^{48}$ bytes (i.e., 256~TB).

\end{document}